\documentclass[twocolumn]{aastex701}
\usepackage{amsmath}
\usepackage{wrapfig}
\usepackage[T1]{fontenc}

\newcommand{\water}{H$_2$O}
\newcommand{\cotwo}{CO$_2$}
\newcommand{\afe}{[$\alpha$/Fe]}
\newcommand{\feh}{[Fe/H]}
\newcommand{\ofe}{[O/Fe]}
\newcommand{\cfe}{[C/Fe]}
\newcommand{\coratio}{C/O}
\definecolor{csolar}{HTML}{000000}
\definecolor{cscaled}{HTML}{FD9668}
\definecolor{clow}{HTML}{7B4FA3}
\definecolor{chigh}{HTML}{D6456C}
\graphicspath{{figures/}}

\begin{document}

\title{Metal-Poor but Water-Rich: The Protoplanetary Disks of $\alpha$-Enhanced Stars}

\author[orcid=0000-0002-4489-3168]{J\'ea~Adams Redai}
\affiliation{Center for Astrophysics $\vert$ Harvard \& Smithsonian, 60 Garden Street, Cambridge, MA 02138, USA}
\email{jea.adams@cfa.harvard.edu}

\author[orcid=0000-0002-0150-0125]{Jenny Calahan}
\affiliation{Max-Planck-Institut f\"ur Astronomie, K\"onigstuhl 17, 69117 Heidelberg, Germany}
\email{jecalahan@mpia.de}

\author[orcid=0000-0001-8798-1347]{Karin~I.~\"Oberg}
\affiliation{Center for Astrophysics $\vert$ Harvard \& Smithsonian, 60 Garden Street, Cambridge, MA 02138, USA}
\email{koberg@cfa.harvard.edu}

\author[orcid=0000-0003-2253-2270]{Sean~M.~Andrews}
\affiliation{Center for Astrophysics $\vert$ Harvard \& Smithsonian, 60 Garden Street, Cambridge, MA 02138, USA}
\email{sandrews@cfa.harvard.edu}

\author[orcid=0000-0003-2014-2121]{Alice Booth}
\affiliation{Center for Astrophysics $\vert$ Harvard \& Smithsonian, 60 Garden Street, Cambridge, MA 02138, USA}
\email{alice.booth@cfa.harvard.edu}

\author[orcid=0000-0001-6396-8439]{William Balmer}
\affiliation{Center for Interdisciplinary Exploration and Research in Astrophysics (CIERA), Northwestern University, 1800 Sherman Ave, Evanston, IL 60201, USA}
\email{balmer@northwestern.edu}

\author[orcid=0000-0002-0572-8012]{Vedant Chandra} 
\affiliation{Center for Astrophysics $\vert$ Harvard \& Smithsonian, 60 Garden Street, Cambridge, MA 02138, USA}
\email{vedant.chandra@cfa.harvard.edu}

\begin{abstract}
Metal-poor disks are thought to lack the inventory of solids needed to form giant planets, yet hot Jupiters have been found around stars with metallicities as low as \feh\ $=-0.7$. Stars at these metallicities tend to be enhanced in the $\alpha$ elements O, Mg, and Si relative to Fe, and there are hints that the planet hosts tend to have especially high \afe. We explored how $\alpha$-enhancement alters the chemistry of the disk material, and whether those changes could affect planet formation. We used the thermochemical code Dust And LInes (DALI) to simulate the evolution of O and C in a protoplanetary disk with a bulk metallicity of \feh\ $=-0.5$. We adopted the median high-$\alpha$ and low-$\alpha$ compositions measured by APOGEE and compared them to a scaled-solar disk, in which every element is reduced by the same factor as Fe. In the high-$\alpha$ disk, the enhanced O was mainly incorporated into water and \cotwo\ ice. The solids between 2 and 10 au carried 2.8$\times$ as much ice per unit of refractory dust as the scaled-solar disk, whether the O was initially partitioned into water or atoms. The inventory of solids is therefore what changes with $\alpha$-enhancement. The extra ice raised the solid mass beyond the water snowline by 30\%, which may help giant planet cores form in metal-poor disks. If so, giant planets should be more common around high-$\alpha$ stars than around low-$\alpha$ stars at the same \feh.

\end{abstract}

\section{Introduction} \label{sec:intro}

The Sun formed late, about 4.57 Gyr ago \citep{connelly12}, after our Galaxy had already experienced about 9 Gyr of star formation and chemical enrichment. That very enrichment may be why our solar system hosts a Jupiter-mass planet. In the solar neighborhood, the occurrence of giant planets rises steeply with metallicity \citep{santos04, fischer05, johnson10}, and for historical reasons that metallicity means iron (Fe). The simplest interpretation of this trend is that higher metallicity implies more refractory solids in the disk, which are primarily composed of Fe, Mg, and Si oxides, and therefore a higher probability of building solid cores beyond the critical mass required to accrete a substantial atmosphere. A disk with less Fe therefore has fewer of the solids a giant planet core needs \citep{pollack96, ida04}. Yet, star formation peaked about 8--11 Gyr ago in our Galaxy, when the gas forming stars had \feh\ of only $-0.5$ to $-0.3$, or about a third to a half of the solar Fe abundance \citep{xiang22, madau14}. If the trend with \feh\ holds, the richest epoch of star formation in the Galaxy may have made few of its giant planets.

\begin{figure*}[t]
\centering
\includegraphics[width=0.85\textwidth]{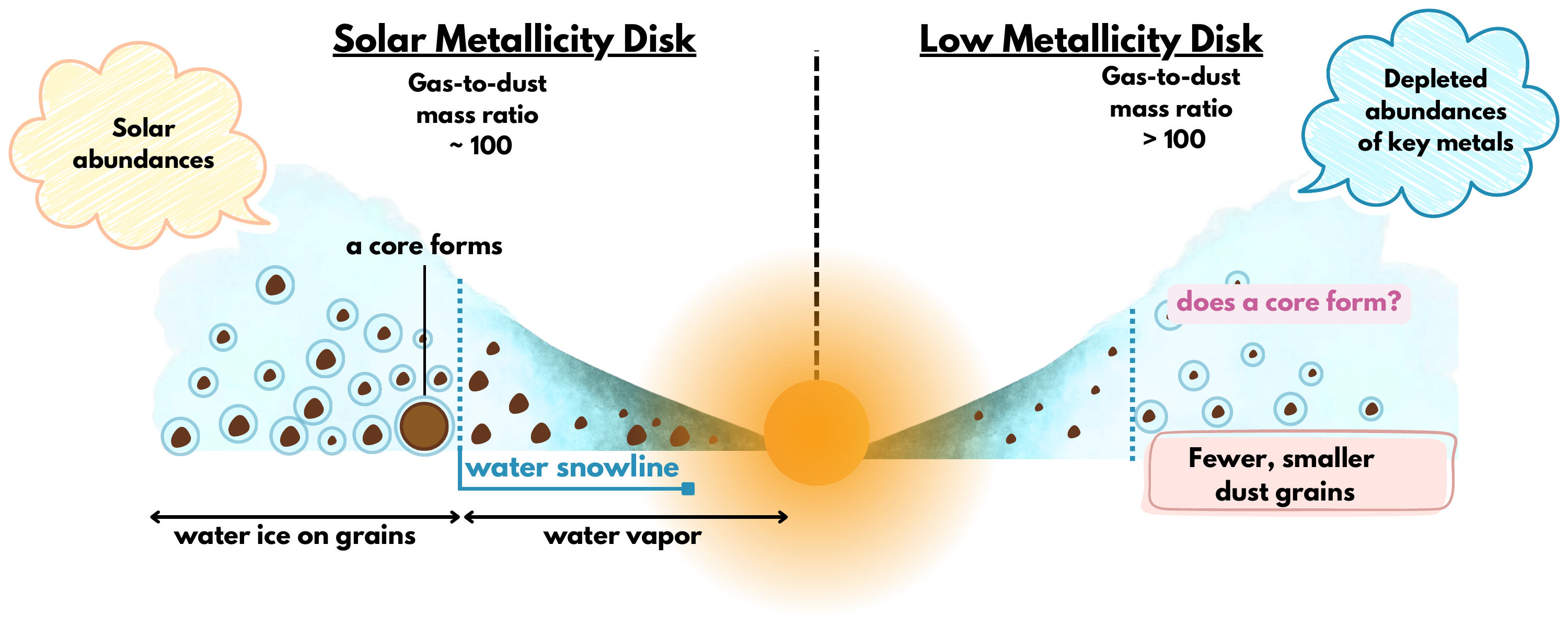}
\caption{Schematic of a solar-metallicity disk (left) and a scaled-solar metal-poor disk (right). Lower Fe, Mg, Si, C, N, and O abundances and a higher gas-to-dust ratio leave fewer grains, so core growth beyond the water snowline should be less efficient. The $\alpha$-enhanced disks modeled here are a third case, with the Fe and dust of the right panel and much of the O of the left.}
\label{fig:cartoon}
\end{figure*}

Even so, the Galaxy at the epoch of peak star formation did produce at least some giant planets. Over 50 planets are now known around confirmed thick-disk stars, and they include gas giants \citep{ferreira26, rodriguezmartinez26, 2026arXiv261022254D}. At the metal-poor extreme, hot Jupiters orbit WASP-112, WASP-98, and TOI-7169 at \feh\ of $-0.6$ to $-0.7$ \citep{anderson14, hellier14, simon26}, and a brown dwarf transits a thick-disk star at \feh\ $=-0.8$ \citep{adamsredai26}. Small planets do appear to be less common around thick-disk stars than around thin-disk stars \citep{zink23}. However, the measured \feh\ trend explains less than 20\% of this deficit, and it has been attributed to external irradiation of the disks and not to a lack of solids \citep{hallatt25}. Under core accretion, each giant planet needed a core of roughly 10~M$_\oplus$ to form. Even at solar metallicity, the dust masses measured at millimeter wavelengths for most disks are lower than the mass of solids needed to build the known exoplanet population, a mismatch that is usually attributed to early planet formation \citep{najita14, manara18} or to optically thick dust. A metal-poor disk in which every element is reduced by the same factor as Fe, which we call scaled-solar, has even fewer solids (Figure~\ref{fig:cartoon}), so forming a giant planet core at low metallicity should be even less efficient.

Still, Fe is only a proxy for the natal disk's building blocks. It is not the only element that forms solids, and it was enriched more slowly than the other metals. This means that \feh\ becomes a less meaningful measure of the metal content toward the peak of Galactic star formation \citep{xiang22}. Core-collapse supernovae enriched the ISM with $\alpha$ elements like O, Mg, Si, and S within the first tens of Myr of star formation, while most Fe comes from Type Ia supernovae, whose white dwarf progenitors take from a hundred Myr to several Gyr to explode \citep{tinsley79, maoz14, matteucci21}. Consequently, a star born early carries more of the $\alpha$ elements per atom of Fe \citep{kobayashi20}. The Milky Way's stars record this history as two sequences in the \afe\ versus \feh\ plane. The high-$\alpha$ sequence, which is sometimes called the chemical thick disk, formed first and quickly, and the low-$\alpha$ sequence, the chemical thin disk, assembled over the following 8 Gyr at a lower star formation rate \citep{haywood13, snaith14, haywood16, belokurov22, xiang22, chandra24}.

In a protoplanetary disk, this $\alpha$-enhancement of older Milky Way stars (\ofe\ $=+0.32$ on the high-$\alpha$ sequence at \feh\ $=-0.5$) corresponds to increases in elements that comprise dominant molecular carriers, notably O. Specifically, a high-$\alpha$ star at \feh\ $=-0.5$ carries about 1.5$\times$ the O per Fe atom of a low-$\alpha$ (thin-disk) star at the same \feh. Meanwhile, C only experiences a slight enhancement, mainly from asymptotic giant branch stars and massive-star winds, so it rises far less than O along the high-$\alpha$ sequence \citep{weinberg19, amarsi19, griffith22}. Whether that matters for the planets it forms is unclear, but there are hints that it does. Notably, metal-poor planet hosts appear to be $\alpha$-enhanced relative to field stars at the same \feh\ \citep{adibekyan12a, adibekyan12b, rodriguezmartinez26}.

How does that extra O affect the protoplanetary disk? Volatile O that is not locked in CO or \cotwo\ ends up in water vapor or ice, with water ice carrying most of the volatile O beyond the snowline in a solar-abundance disk \citep{oberg11, boogert15, eistrup16, oberg21}. We might therefore expect that the building blocks of metal-poor stars are water-rich. Stoichiometric and equilibrium condensation models, which distribute the elemental abundances of a host star among the minerals and ices of its disk, find that the water mass fraction of planetary building blocks depends on the $\alpha$ abundance of the host star \citep{santos17, cabral19, bitsch20, cabral23}. These models do not include disk chemistry, so they do not follow how the O is divided between \water, \cotwo, and CO as the disk evolves. The \citet{bitsch20} models also vary \feh\ and \afe\ together, so the two effects cannot be separated. A population synthesis that includes the $\alpha$ pattern predicts that giant planets should be very rare, below 1\%, around thick-disk stars, since the pebble flux follows the lower metal content of these stars \citep{nielsen23}. That model raises C in step with O and Mg, so the excess O does not enhance the water relative to a scaled-solar composition. No thermochemical disk model has varied \afe\ at fixed \feh\ and followed the O among \water, \cotwo, and CO.

We used the thermochemical code Dust And LInes (DALI) to compute the O and C budgets of disks with sub-solar \feh\ and $\alpha$-enhanced abundance patterns. We held the disk structure fixed so that composition was the only variable. Section~\ref{sec:model} describes the disk, the chemical network, and how the abundance patterns from the Apache Point Observatory Galactic Evolution Experiment (APOGEE) enter the models. Section~\ref{sec:results} presents the O and C of the disk in vapor and ice after 1 Myr. Section~\ref{sec:discussion} discusses what the vapor and ice content means for the planets these disks form.

\begin{deluxetable*}{lcl}
\tablecaption{Parameters of the Solar-Metallicity Disk Model \label{tab:disk}}
\tablewidth{0pt}
\tablehead{\colhead{Factor} & \colhead{Value} & \colhead{Description}}
\startdata
$M_{\rm gas}$ (M$_\odot$)            & 0.03                      & Total disk gas mass \\
$M_{\rm dust}/M_{\rm gas}$           & 0.0072                    & Dust-to-gas mass ratio ($10^{-2}$ relative to hydrogen) \\
$M_{\rm small\,dust}$                & $M_{\rm dust}\times0.01$  & Total mass of the small dust population \\
$M_{\rm large\,dust}$                & $M_{\rm dust}\times0.99$  & Total mass of the large dust population \\
$r_{\rm in}$ (au)                    & 0.1                       & Inner radius of the disk and grid \\
$r_{\rm out}$ (au)                   & 378                       & Outer radius of the disk and grid \\
$r_c$ (au)                           & 50                        & Characteristic radius of the gas and dust populations \\
$h_c$ [gas and small dust] (au)      & 5                         & Scale height of the gas and small dust at $r_c$ \\
$h_c$ [large grains] (au)            & 1                         & Scale height of the large dust population at $r_c$ \\
$\gamma$                             & 1.0                       & Power index for the disk surface density \\
$\psi$                               & 1.1                       & Power index for the scale height \\
$\dot M$ (M$_\odot$ yr$^{-1}$)       & $10^{-10}$                & Accretion rate \\
$L_{\rm X}$ (erg s$^{-1}$)           & $10^{30}$                 & X-ray luminosity \\
$\zeta_{\rm CR}$ (s$^{-1}$)          & $1.36\times10^{-18}$      & Cosmic-ray ionization rate \\
\enddata
\tablecomments{The physical structure was calculated using Equations (1)--(4) and the above values. At \feh\ $=-0.5$, the dust-to-gas ratio and the dust masses are lower by a factor of $10^{0.5}$.}
\end{deluxetable*}

\section{Model} \label{sec:model}

\subsection{Physical structure and radiation field} \label{sec:structure}

This project used DALI \citep{bruderer12, bruderer13}, a 2D thermochemical code that takes in a user-defined gas and dust density structure, a stellar spectrum, a chemical network, and initial chemical abundances. It solves the dust temperature by continuum radiative transfer, and then iterates the gas temperature and the chemistry to a self-consistent solution. Table~\ref{tab:disk} lists the parameters of our disk model. The fiducial model was a T Tauri disk around a 0.6~M$_\odot$ K star of 1.1~L$_\odot$. Its spectrum included the ultraviolet excess from accretion at a rate of $10^{-10}$ M$_\odot$ yr$^{-1}$, which also set the viscous heating of the midplane \citep{dalessio98, bitsch15}. The disk had a gas mass of 0.03~M$_\odot$, which is 5\% of the stellar mass, and a characteristic radius of 50 au. The dust-to-gas mass ratio was 0.0072 at solar metallicity, which is a dust-to-hydrogen mass ratio of $10^{-2}$. The dust mass was 72~M$_\oplus$. For comparison, the Molecules with ALMA at Planet-forming Scales (MAPS) models of the T Tauri disks IM Lup, GM Aur, and AS 209 have gas masses of 0.2, 0.2, and 0.0045~M$_\odot$ and characteristic radii of 100, 176, and 80 au \citep{zhang21}. Our disk is therefore intermediate in mass and more compact, and thus denser. The cosmic-ray ionization rate was $1.36\times10^{-18}$ s$^{-1}$, the value adopted for those models \citep{zhang21}. The X-ray luminosity was $10^{30}$ erg s$^{-1}$, which is close to the saturation level of $L_{\rm X}/L_{\rm bol}=10^{-3.7}$ measured for classical T Tauri stars \citep{telleschi07}. The density structure followed the parametrization of \citet{calahan26} with a tapered power law in surface density and a flaring scale height \citep{lyndenbell74, hartmann98, andrews09, du14},
\begin{equation}
\rho(r, z) = \frac{\Sigma(r)}{\sqrt{2\pi}\,h}\exp\left[-\frac{1}{2}\left(\frac{z}{h}\right)^2\right],
\end{equation}
where
\begin{equation}
h = h_c\left(\frac{r}{r_c}\right)^{\psi}
\end{equation}
and
\begin{equation}
\Sigma(r) = \Sigma_c\left(\frac{r}{r_c}\right)^{-\gamma}\exp\left[-\left(\frac{r}{r_c}\right)^{2-\gamma}\right].
\end{equation}
$\Sigma_c$ follows from the total gas mass and the inner and outer radii,
\begin{equation}
\Sigma_c = M_{\rm gas}\left(\frac{2-\gamma}{2\pi r_c^2}\right)\left[e^{-(r_{\rm in}/r_c)^{2-\gamma}} - e^{-(r_{\rm out}/r_c)^{2-\gamma}}\right]^{-1}.
\end{equation}
The dust was in two populations, with 99\% of the mass in large grains whose scale height was 0.2$\times$ that of the gas and the rest in small grains that followed the gas.

\begin{figure*}[t]
\centering
\includegraphics[width=\textwidth]{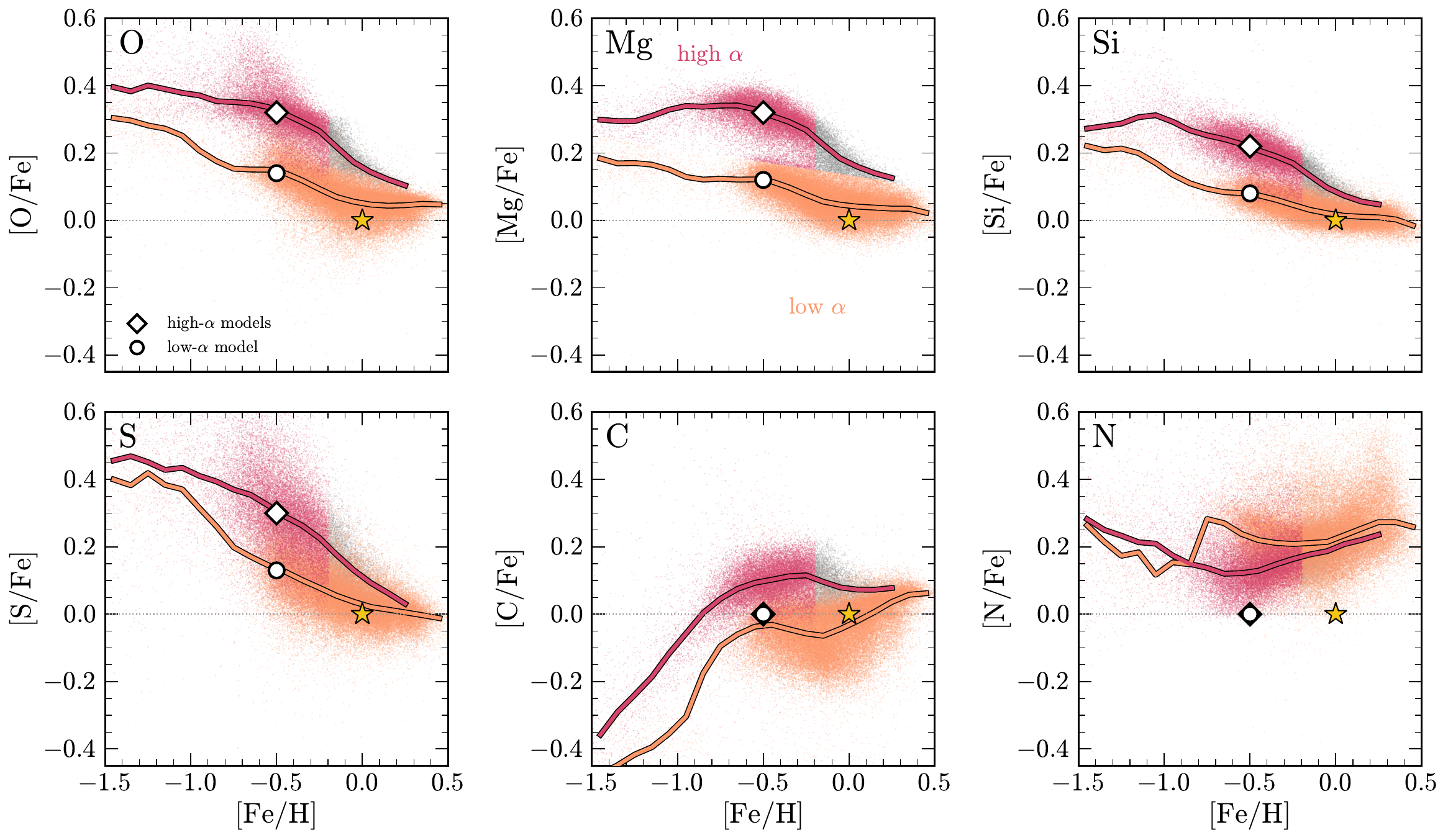}
\caption{[X/Fe] versus \feh\ for O, Mg, Si, S, C, and N in 104,725 giants from APOGEE Data Release 17 (DR17), split at the gap in [Mg/Fe] into the high-$\alpha$ sequence (pink) and the low-$\alpha$ sequence (orange), with the running median of each drawn as a curve. The diamond marks the values adopted for the high-$\alpha$ model at \feh\ $=-0.5$, and the circle the low-$\alpha$ model. For C and N they sit at zero, since the giant abundances of those two elements are altered by dredge-up. The star symbol marks the Sun.}
\label{fig:apogee}
\end{figure*}

\subsection{Chemical network and initial abundances} \label{sec:chemistry}

The chemical network was the reduced UMIST-based network of \citet{bruderer12}, with 10 elements (H, He, C, N, O, Mg, Si, S, Fe, and a polycyclic aromatic hydrocarbon (PAH) pseudo-element), 109 species, and 1463 reactions. It includes CO, N$_2$, and \water\ self-shielding, X-ray secondary ionization, freeze-out, thermal and non-thermal desorption, and grain-surface hydrogenation. Time-dependent chemistry was integrated to $10^{13.5}$ s, which is 1 Myr, in every model.

The fiducial models started from the molecular initial abundances of \citet{bosman18}. In these, CO is the main volatile C reservoir and \cotwo\ is set to 10\% of CO, so C was carried by CO and \cotwo\ in the ratio 10:1. The remaining O was carried by \water. N was carried by N$_2$, with 3.5\% in NH$_3$, and S by H$_2$S. Table~\ref{tab:models} lists the initial abundances of every model. The solar model had C $=1.11\times10^{-4}$ and O $=2.39\times10^{-4}$ per H nucleus, which gives a \coratio\ of 0.464. These are volatile abundances, which exclude the C and O locked in refractory dust, and we refer to them as solar throughout. Mg, Si, and Fe entered only at their depleted gas-phase values, as the network does not follow the refractory grain material.

A molecular start assumes that the disk inherits its volatiles from the star-forming cloud, which is a common assumption in disk chemical models \citep{eistrup16, bosman18}. The alternative is a chemical reset, in which the volatiles start as atoms \citep{eistrup16}. For water, inheritance is supported by the deuterium enrichment of water in the solar system and in the disk of V883 Ori \citep{cleeves14, tobin23}. We adopted the molecular start for the fiducial models, and tested an alternative in which the O added by the $\alpha$-enhancement started as atoms (Appendix~\ref{app:sensitivity}).

\subsection{Metallicity and $\alpha$-enhancement} \label{sec:abundances}

When considering metallicity in this model, we varied the initial elemental abundances and the dust mass. In the scaled-solar models, the abundance of every element apart from H and He was multiplied by $10^{[\mathrm{Fe/H}]}$ and placed in the same initial carriers. \water, CO, and \cotwo\ therefore all scaled with Fe, and the input \coratio\ stayed at 0.464. The gas-to-dust ratio in every cell was multiplied by $10^{-[\mathrm{Fe/H}]}$, so the dust mass followed Fe while the gas density, the settling, and the grain size distribution were unchanged. At \feh\ $=-0.5$, the dust mass was 23~M$_\oplus$.

The stars of the Milky Way at sub-solar \feh\ divide into two sequences in the \afe\ versus \feh\ plane. To model the disks of these stars, we took the abundance patterns from APOGEE DR17 \citep{abdurrouf22}, whose infrared spectra of 104,725 giants with S/N $>80$, clean abundance flags, and $1 < \log g < 3.8$ give O, Mg, Si, and S for both sequences across the \feh\ range we modeled (Figure~\ref{fig:apogee}). We split the sequences at the gap in [Mg/Fe] and took the median [X/Fe] of each in a 0.2 dex bin around \feh\ $=-0.5$, where both sequences are well populated. The C and N of giants are altered by first dredge-up and do not represent the natal composition, so we did not take them from APOGEE and held \cfe\ $=$ [N/Fe] $=0$ in the fiducial high-$\alpha$ and low-$\alpha$ models. Dwarf surveys, which are free of dredge-up, find the high-$\alpha$ sequence about 0.1 dex above the low-$\alpha$ one in \cfe\ \citep{amarsi19, franchini20, delgadomena21}. We test the effect of this difference in Appendix~\ref{app:sensitivity}.

In the high-$\alpha$ and low-$\alpha$ models, O, Mg, Si, and S were enhanced by the median [X/Fe] of each sequence at fixed Fe, C, and N. The O enhancements are \ofe\ $=+0.14$ and $+0.32$ for the low-$\alpha$ and high-$\alpha$ sequences (Table~\ref{tab:models}). Compared to the scaled-solar case, this lowered the input \coratio\ from 0.464 to 0.336 for the low-$\alpha$ pattern and to 0.222 for the high-$\alpha$ pattern. Since C was unchanged, the CO and \cotwo\ inputs were unchanged, while entering the remaining O as \water\ resulted in an excess of \water.

The dust mass followed Fe in all of the fiducial models, so a high-$\alpha$ or low-$\alpha$ model differed from the scaled-solar model only in its initial abundances. A high-$\alpha$ disk likely has more dust, since Mg and Si are also enhanced. For dust that is two-thirds silicates and one-third carbonaceous material by mass, scaling the silicates with Si ([Si/Fe] $=+0.22$) gives the high-$\alpha$ disk 44\% more dust than the scaled-solar disk. We test this case in Appendix~\ref{app:sensitivity}. The PAH abundance was held at the fiducial value in every model, since the depletion of PAHs in disks relative to the interstellar medium is an empirical value with no established metallicity scaling.

\begin{deluxetable*}{lccccccccccc}
\tabletypesize{\footnotesize}
\tablecaption{Model Compositions and Initial Conditions \label{tab:models}}
\tablewidth{0pt}
\tablehead{\colhead{Model} & \colhead{\feh} & \colhead{\ofe} & \colhead{\cfe} & \colhead{C/H} & \colhead{O/H} & \colhead{\coratio} & \colhead{\water} & \colhead{CO} & \colhead{\cotwo} & \colhead{O} & \colhead{H/dust}}
\startdata
\textcolor{csolar}{\textbf{Solar}}                        & $0$    & $0$     & $0$    & 11.1 & 23.9 & 0.464 & 11.8 & 10.1 & 1.00 & 0    & 100 \\
\textcolor{cscaled}{\textbf{Scaled solar}}                & $-0.5$ & $0$     & $0$    & 3.51 & 7.56 & 0.464 & 3.73 & 3.19 & 0.32 & 0    & 316 \\
\textcolor{clow}{\textbf{Low-$\alpha$}}                   & $-0.5$ & $+0.14$ & $0$    & 3.51 & 10.4 & 0.336 & 6.61 & 3.19 & 0.32 & 0    & 316 \\
\textcolor{chigh}{\textbf{High-$\alpha$}}                 & $-0.5$ & $+0.32$ & $0$    & 3.51 & 15.8 & 0.222 & 12.0 & 3.19 & 0.32 & 0    & 316 \\
\hline
\textcolor{clow}{Low-$\alpha$, reset}                  & $-0.5$ & $+0.14$ & $0$    & 3.51 & 10.4 & 0.336 & 3.73 & 3.19 & 0.32 & 2.88 & 316 \\
\textcolor{chigh}{High-$\alpha$, reset}                & $-0.5$ & $+0.32$ & $0$    & 3.51 & 15.8 & 0.222 & 3.73 & 3.19 & 0.32 & 8.23 & 316 \\
\textcolor{chigh}{High-$\alpha$, \cfe\ $=+0.1$}           & $-0.5$ & $+0.32$ & $+0.1$ & 4.42 & 15.8 & 0.280 & 11.0 & 4.02 & 0.40 & 0    & 316 \\
\textcolor{chigh}{High-$\alpha$, refractory dust}         & $-0.5$ & $+0.32$ & $0$    & 3.51 & 15.8 & 0.222 & 12.0 & 3.19 & 0.32 & 0    & 220 \\
\textcolor{chigh}{High-$\alpha$, \cfe\ $+$ dust}                    & $-0.5$ & $+0.32$ & $+0.1$ & 4.42 & 15.8 & 0.280 & 11.0 & 4.02 & 0.40 & 0    & 207 \\
\enddata
\tablecomments{Abundances are per H nucleus in units of $10^{-5}$. \water, CO, \cotwo, and O are the initial carriers of the O and C. In the reset models, the excess O starts as atoms. \ofe\ is the APOGEE DR17 median of each sequence in a 0.2 dex bin around \feh\ $=-0.5$. H/dust is the column-integrated ratio of hydrogen mass to dust mass, which is 0.72 times the gas-to-dust ratio. Model names are colored as in Figure~\ref{fig:coratio}.}
\end{deluxetable*}

\section{Results} \label{sec:results}
 
The models give the temperature and the abundance of every species as a function of radius and height (Appendix~\ref{app:maps}; see also \citealt{bruderer12}). We vertically integrated the gas, the dust, and each O and C carrier in the gas and in the ice to obtain radial profiles of their column densities. We define the snowline of a species as the radius where its ice column equals its vapor column. The temperature and density structures are nearly the same in all of the fiducial models at \feh\ $=-0.5$, since they share the same dust, and the water snowline falls between the same two grid cells, at 0.52 and 0.58 au, in every model. Table~\ref{tab:outputs} lists the interpolated radius.

We compared the models in two regions. The inner region, from 0.2 to 0.5 au, is inside the water snowline, where all of the volatile O and C is in the gas. It excludes the cells at the inner rim, where the water vapor abundance is up to 2$\times$ higher, and the cells at the snowline. The outer region, from 2 to 10 au, is between the \cotwo\ and CO snowlines, where \water\ and \cotwo\ are frozen, CO is in the gas, and the ice composition does not change with radius. We averaged the vapor abundances and the gas-phase \coratio\ over the inner region, and the ice fractions and the ice \coratio\ over the outer region.

\subsection{The solar-composition disk} \label{sec:fiducial}
 
In the solar-composition model, water vapor was about 0.15\% of the gas mass in the inner region (Figure~\ref{fig:water}). The water snowline was at 0.56 au, where the midplane is near 150 K. When discussing ice fractions, we refer to the mass of an ice divided by the mass of the solids, where the solids are the refractory dust and the different ice species. In the outer region, water ice was 15\% of the mass of the solids and \cotwo\ ice another 3\%. CO ice appeared only beyond the CO snowline, which was at 13 au at the midplane, and reached up to 9\% of the solids (Figure~\ref{fig:carbon}). The \cotwo\ snowline was at 1.5 au. In the inner region, the gas-phase \coratio\ was the input value of 0.46 (Figure~\ref{fig:coratio}). Between the \water\ and \cotwo\ snowlines, it rose to 0.9 as the water froze while CO and \cotwo\ stayed in the gas. Beyond the \cotwo\ snowline it reached 1.0, since CO is then the main carrier of both elements in the gas. In the outer region, most of the volatile O was in \water\ and \cotwo\ ice, while most of the C remained in CO gas (Figure~\ref{fig:carbon}). Little CO was converted to \cotwo\ over 1 Myr. Every other model is compared to these values.

\subsection{A scaled-solar metal-poor disk} \label{sec:scaled}
 
Reducing every element apart from H and He by a factor of three (to \feh\ $=-0.5$) lowered the water vapor and the water ice reservoir by the same factor of three and left the water ice fraction of the solids unchanged, within 1\% of the solar value (Figure~\ref{fig:water}). The ice fraction stayed the same since the dust was reduced by the same factor as the O. The chemistry was also nearly unchanged despite the lower dust mass and the reduced shielding. The vapor and ice profiles of \water, CO, and \cotwo\ have the same shapes as in the solar model (Figures~\ref{fig:water} and \ref{fig:carbon}), and CO held 79\% of the C between 2 and 10 au, compared to 84\% in the solar model. The lower dust mass also had little effect on the temperature structure. In our disk model, the midplane temperature inside 10 au changed by a median of 6\%, which is comparable to the cell-to-cell noise of the Monte Carlo radiative transfer, and the water snowline stayed between the same two grid cells. The \cotwo\ ice fraction over 2 to 10 au was nearly unchanged, at 3\% to 4\%, and the gas-phase \coratio\ inside the snowline was the same, since every element scaled together. The solids in a scaled-solar metal-poor disk therefore have the same composition as in a solar disk, and there are fewer of them.

\subsection{$\alpha$-enhancement} \label{sec:alpha}

\begin{figure*}[t]
\centering
\includegraphics[width=0.8\textwidth]{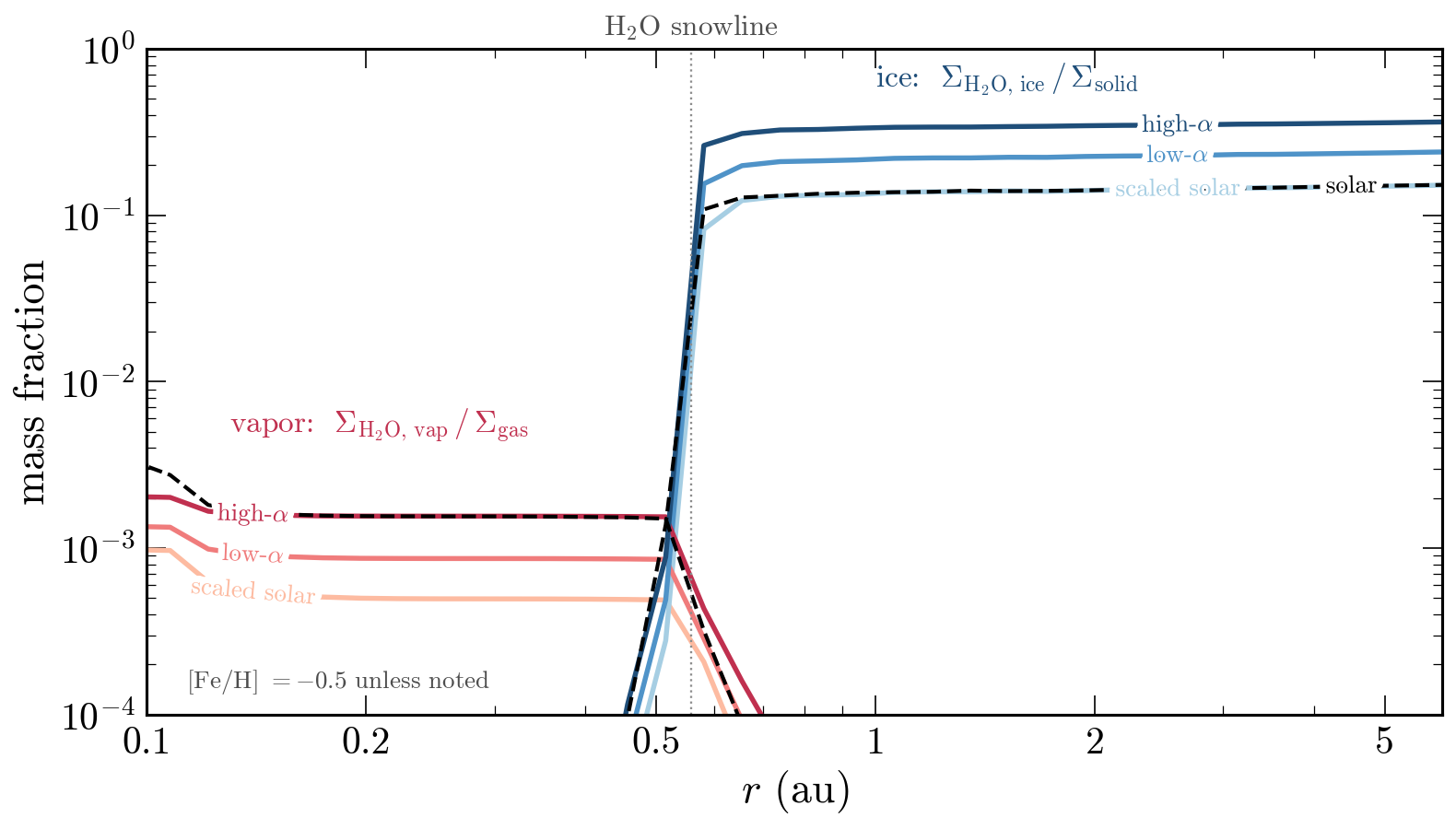}
\caption{Column-integrated water budget at 1 Myr for the three \feh\ $=-0.5$ models, with the solar model (black dashed) for reference. Water vapor (pinks) is the water vapor surface density divided by the gas surface density, and water ice (blues) is the water ice surface density divided by the solid surface density, where the solids are the dust plus every ice. Colors run lighter to darker for the scaled-solar, low-$\alpha$, and high-$\alpha$ compositions. The dotted line, labeled above the panel, is the solar-model snowline at 0.56 au, and the axis is cut at 6 au. Scaling every element with Fe lowers the vapor by the same factor and leaves the ice fraction at the solar value, while adding O at fixed Fe raises both.}
\label{fig:water}
\end{figure*}

\begin{figure*}[t]
\centering
\includegraphics[width=\textwidth]{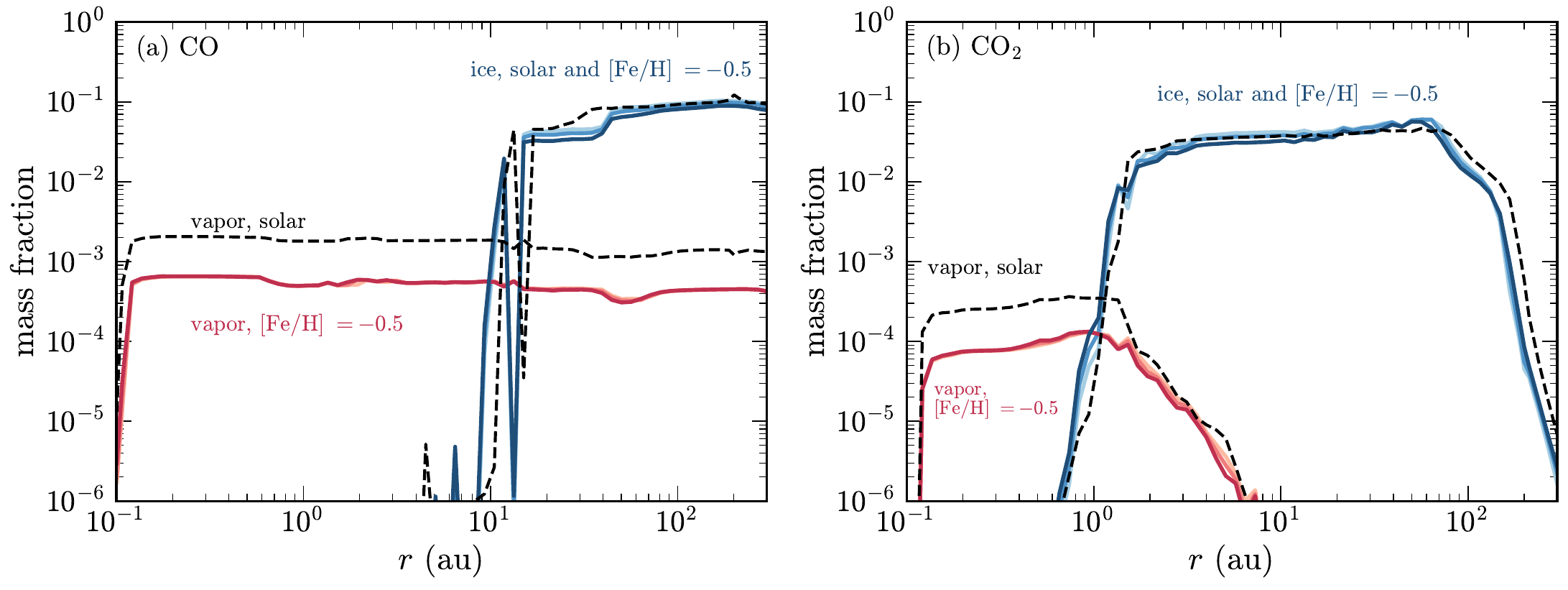}
\caption{The same models and colors as Figure~\ref{fig:water}, for (a) CO and (b) \cotwo. In each panel, the upper blue curves are the ice as a mass fraction of the solids, and the lower pink curves are the vapor as a mass fraction of the gas, as in Figure~\ref{fig:water}. The solar model is black dashed. The three compositions are indistinguishable in CO and differ in \cotwo\ ice by at most 0.01 of the solid mass while the water ice fraction more than doubles. The scatter in the CO ice between 10 and 20 au follows cell-to-cell noise of a few K in the midplane dust temperature from the Monte Carlo radiative transfer, since CO freezes out near 20 K.}
\label{fig:carbon}
\end{figure*}

\begin{figure*}[t]
\centering
\includegraphics[width=0.8\textwidth]{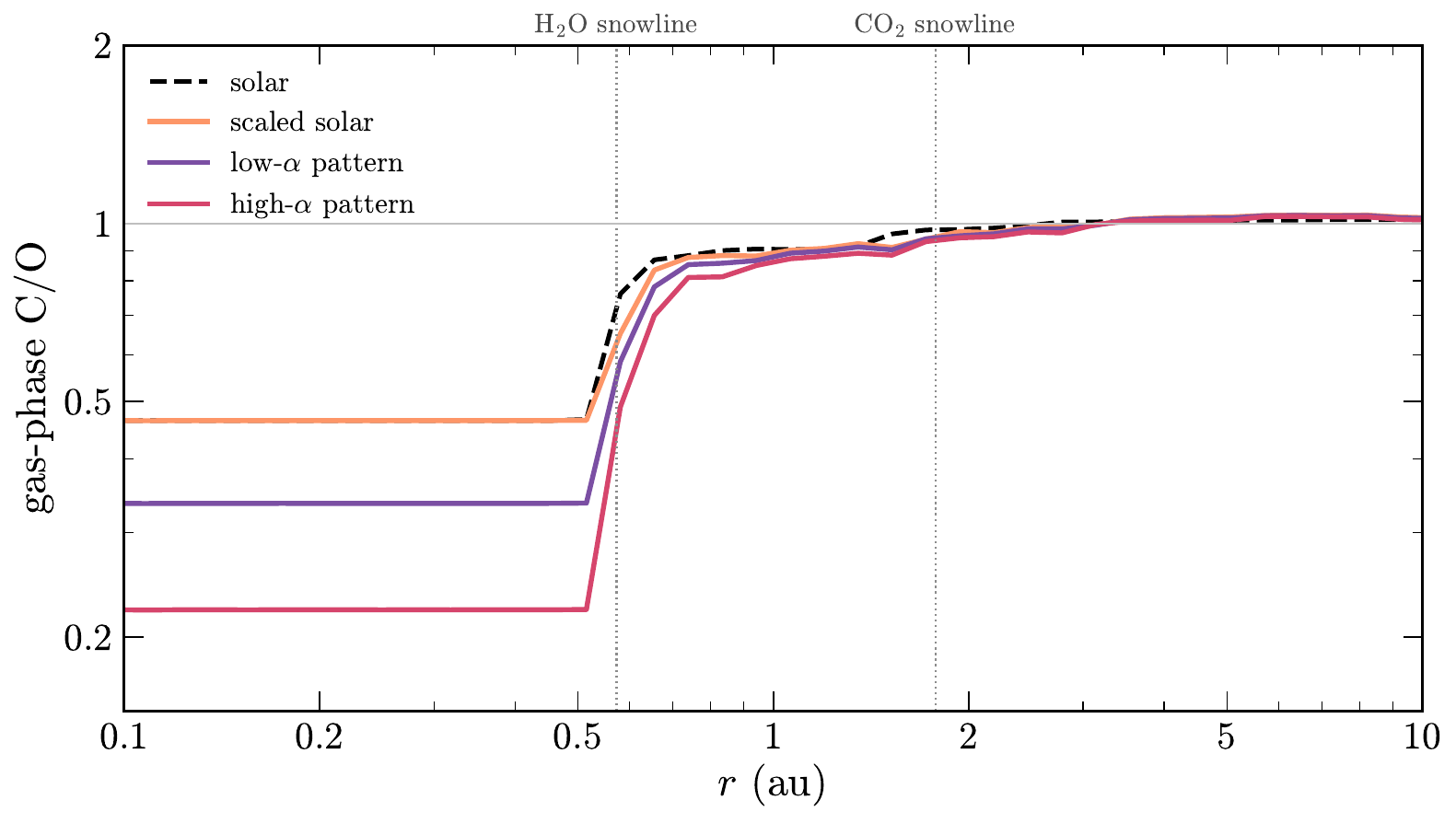}
\caption{Elemental \coratio\ of the gas, summed over every gas-phase species, for the three \feh\ $=-0.5$ models and the solar model (black dashed). The dotted lines are the \water\ and \cotwo\ snowlines of the scaled-solar \feh\ $=-0.5$ model, at 0.57 and 1.8 au. Inside the water snowline the gas \coratio\ is the input value of each composition, 0.46, 0.34, and 0.22. Between the two snowlines the water has frozen while CO and \cotwo\ have not, so it rises to about 0.9 in every model. Beyond the \cotwo\ snowline, CO is the main carrier of both C and O in the gas, and the \coratio\ is close to 1.}
\label{fig:coratio}
\end{figure*}

\begin{figure*}[t]
\centering
\includegraphics[width=\textwidth]{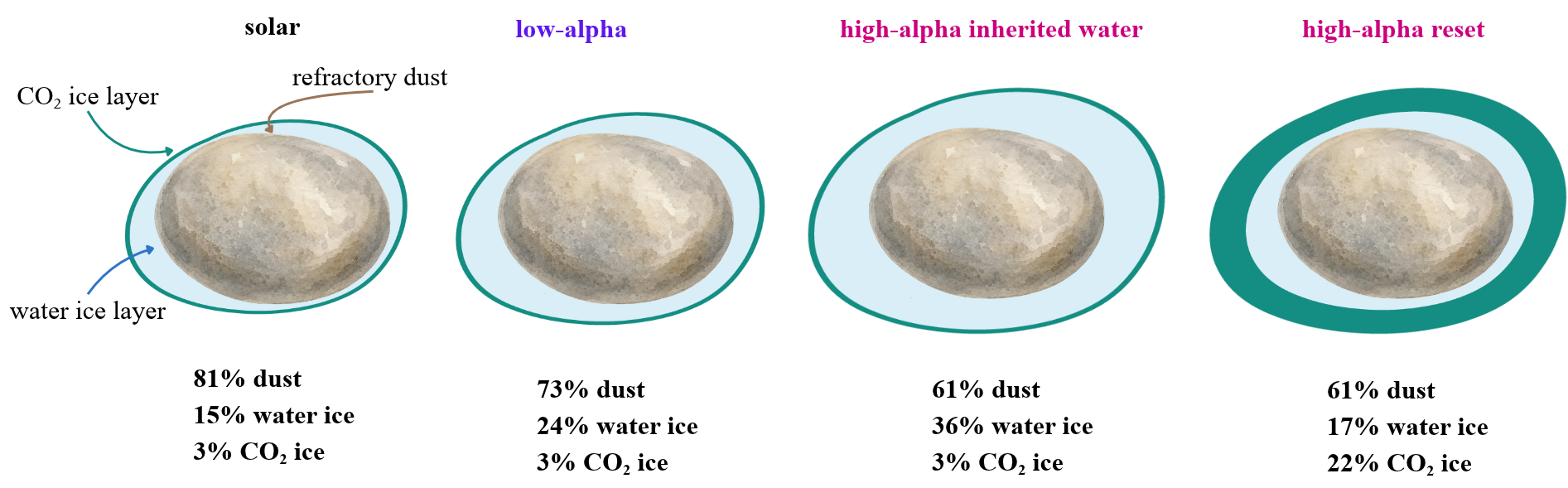}
\caption{Cross-sections of a solid grain between 2 and 10 au, with a refractory dust core, a water ice layer, and a \cotwo\ ice layer. The percentages are the mass fractions of the solids in each model (Table~\ref{tab:outputs}). The scaled-solar grain at \feh\ $=-0.5$ matches the solar grain to within one percentage point. In the first three grains, the excess O is inherited as water. In the reset grain, the excess O starts as atoms, and most of the added ice is \cotwo. The two high-$\alpha$ grains carry the same total mass of ice.}
\label{fig:grainice}
\end{figure*}

At \feh\ $=-0.5$, the high-$\alpha$ pattern has twice the O of the scaled-solar model while retaining the same dust mass. In our models, this enhanced O primarily affects the water, since the CO and \cotwo\ initial abundances are limited by the C abundance. After 1 Myr of chemistry, nearly all of the excess O remained in water. The water vapor mass fraction inside the snowline was 3.1$\times$ the scaled-solar value, and the water ice column at 5 au was 3.2$\times$ higher (Table~\ref{tab:outputs}). The \water\ vapor abundance relative to the gas was then equal to the solar value (Figure~\ref{fig:water}). For the ice, the relative O enhancement results in icy solids with a 3$\times$ higher water-ice-to-refractory-dust ratio compared to both the solar and the scaled-solar metal-poor disk models. The overall water ice fraction between 2 and 10 au rose from 15\% to 36\% (Figure~\ref{fig:water}). Over the same region, the mass ratio of all ices to dust rose from 0.23 in the solar and scaled-solar models to 0.37 in the low-$\alpha$ model and 0.63 in the high-$\alpha$ model, which is 2.8$\times$ the scaled-solar value (Table~\ref{tab:outputs}). The low-$\alpha$ pattern has an intermediate water abundance profile, with 1.8$\times$ the water of the scaled-solar disk and a water ice fraction of 24\%. A disk around a high-$\alpha$ star at \feh\ $=-0.5$ therefore has the same mass of water as a solar disk, with a third of the refractory dust. It also has 1.8$\times$ the water of a disk around a low-$\alpha$ star at the same \feh\ (Figure~\ref{fig:grainice}). Summed over the whole disk beyond the water snowline, which includes the CO ice of the outer disk, the solar disk held 93.2~M$_\oplus$ of solids, of which 70.9~M$_\oplus$ was dust and 22.3~M$_\oplus$ was ice. The scaled-solar disk held 29.2~M$_\oplus$, of which 22.4~M$_\oplus$ was dust and 6.8~M$_\oplus$ was ice. The high-$\alpha$ disk held 37.8~M$_\oplus$, of which 22.4~M$_\oplus$ was dust and 15.4~M$_\oplus$ was ice. The extra ice therefore raised the solid mass of the high-$\alpha$ disk by 30\% relative to the scaled-solar disk.

The CO and \cotwo\ vapor and ice are nearly the same in the three models (Figure~\ref{fig:carbon}). Due to the selective increase in water compared to CO, \cotwo, and other C-bearing species, the \coratio\ of the ice between 2 and 10 au fell from 0.08 in the scaled-solar model to 0.03 in the high-$\alpha$ model (Table~\ref{tab:outputs}). In the inner region, the gas-phase \coratio\ equals the input \coratio\ of each model (Figure~\ref{fig:coratio}). Beyond the water snowline, the gas-phase \coratio\ rose to between 0.8 and 1.0 in every model, since CO dominates the gas there. The ice held a larger share of the volatile O in the low-$\alpha$ and high-$\alpha$ models than in the scaled-solar model, while the share of the C in ice at 5 au stayed between 10\% and 12\% in all three (Figure~\ref{fig:carbon}).

We tested the sensitivity of these results to the initial carrier of the excess O, the C abundance, and the dust mass (Appendix~\ref{app:sensitivity} and the lower halves of Tables~\ref{tab:models} and \ref{tab:outputs}). With C enhanced by 0.1 dex, or with the dust mass following the refractory elements, the water ice fraction was 25\% to 34\%. When the excess O started as atoms instead of water, the ice-to-dust ratio of the high-$\alpha$ solids was 0.65 instead of 0.63. However, most of the added ice was \cotwo, and the water ice fraction was 17\%.

\begin{deluxetable*}{lcccccccc}
\tabletypesize{\scriptsize}
\tablecaption{Model Outputs at 1 Myr \label{tab:outputs}}
\tablewidth{0pt}
\tablehead{\colhead{Model} & \colhead{$f_{\rm vap}$} & \colhead{$R_{\rm snow}$} & \colhead{$\Sigma_{\rm ice}$} & \colhead{$f_{\rm H_2O}$} & \colhead{$f_{\rm CO_2}$} & \colhead{ice/dust} & \colhead{\coratio} & \colhead{\coratio} \\ \colhead{} & \colhead{($10^{-4}$)} & \colhead{(au)} & \colhead{(g cm$^{-2}$)} & \colhead{} & \colhead{} & \colhead{} & \colhead{(gas)} & \colhead{(ice)}}
\startdata
\textcolor{csolar}{\textbf{Solar}}         & 15.5 & 0.56 & 0.23  & 0.15 & 0.03 & 0.227 & 0.46 & 0.08 \\
\textcolor{cscaled}{\textbf{Scaled solar}} & 4.95 & 0.57 & 0.072 & 0.15 & 0.04 & 0.230 & 0.46 & 0.08 \\
\textcolor{clow}{\textbf{Low-$\alpha$}}    & 8.64 & 0.57 & 0.13  & 0.24 & 0.03 & 0.372 & 0.34 & 0.05 \\
\textcolor{chigh}{\textbf{High-$\alpha$}}  & 15.5 & 0.56 & 0.23  & 0.36 & 0.03 & 0.635 & 0.22 & 0.03 \\
\hline
\textcolor{clow}{Low-$\alpha$, reset}   & 7.09 & 0.57 & 0.090 & 0.15 & 0.18 & 0.488 & 0.34 & 0.24 \\
\textcolor{chigh}{High-$\alpha$, reset} & 9.52 & 0.57 & 0.12  & 0.17 & 0.22 & 0.648 & 0.22 & 0.26 \\
\textcolor{chigh}{High-$\alpha$, \cfe\ $=+0.1$} & 14.3 & 0.56 & 0.21 & 0.34 & 0.04 & 0.596 & 0.28 & 0.04 \\
\textcolor{chigh}{High-$\alpha$, refractory dust} & 15.5 & 0.56 & 0.23 & 0.28 & 0.02 & 0.441 & 0.22 & 0.03 \\
\textcolor{chigh}{High-$\alpha$, \cfe\ $+$ dust} & 14.3 & 0.57 & 0.21 & 0.25 & 0.03 & 0.393 & 0.28 & 0.04 \\
\enddata
\tablecomments{$f_{\rm vap}$, the water vapor mass fraction of the gas, and the gas \coratio\ are averaged over 0.2 to 0.5 au. $f_{\rm H_2O}$ and $f_{\rm CO_2}$ (ice mass fractions of the solids), the ice-to-dust mass ratio (every ice divided by the refractory dust), and the ice \coratio\ are averaged over 2 to 10 au. $\Sigma_{\rm ice}$ is the water ice surface density at 5 au. All models have \feh\ $=-0.5$ except the solar model.}
\end{deluxetable*}

\section{Discussion} \label{sec:discussion}

\subsection{Volatile-rich solids and core growth} \label{sec:solids}

At fixed \feh, the solids of an $\alpha$-enhanced disk carry more ice per unit of refractory dust than those of a scaled-solar disk (Figure~\ref{fig:grainice}). This holds whether the excess O starts as water or as atoms, and when the dust mass follows the refractory elements (Table~\ref{tab:outputs}).

A core of roughly 10~M$_\oplus$ is 34\% of the solids beyond the water snowline in the scaled-solar disk and 26\% in the high-$\alpha$ disk (Section~\ref{sec:alpha}).

This additional ice may help cores form in a metal-poor disk, since stickier grains can partly compensate for the lower dust mass. The ice content of an aggregate is one of the properties thought to set the outcome of collisions. Laboratory and numerical studies place the fragmentation threshold of silicate aggregates near 1 m s$^{-1}$ and that of water ice near 10 m s$^{-1}$ \citep{wada13, gundlach15}. This means icy grains are effectively ``stickier'', and more likely to grow than fragment during collisions compared to ice-free grains. At the snowline, where pebbles are expected to pile up and facilitate planet formation \citep{stevenson88, ros13, schoonenberg17, drazkowska17}, stickier grains would then shorten the first stage of growth, from dust to pebbles, at fixed solid mass \citep{lambrechts14, johansen17}. This applies to small aggregates. Whether an ice coating still matters once particles have grown to pebble sizes and are accreted onto a core is not known. The tripling of water ice on the solids could therefore speed up planet formation, but whether or not it actually does depends on the grain size distribution and drift in the disk, which are outside the scope of our models. This advantage also may not hold far beyond the snowline, since laboratory ice might lose most of its stickiness below about 180 K \citep{musiolik19}.

\subsection{Giant planet occurrence at low metallicities} \label{sec:occurrence}

The planet--metallicity correlation was measured mostly at solar \feh\ and above, where the abundances of the other metals follow Fe \citep{fischer05, Petigura2018}. It therefore does not show which elements supply the solids that build a giant planet core. At low \feh, the $\alpha$ elements and Fe separate, so their contributions to the solids can be distinguished. If the ice that the $\alpha$ elements provide helps cores form, giant planets should be more common around high-$\alpha$ stars at \feh\ $=-0.5$ than around low-$\alpha$ stars at the same metallicity. Metal-poor giant planet hosts should then lie preferentially on the high-$\alpha$ sequence. If instead the $\alpha$ elements are less effective than Fe at building cores, or if external irradiation removes the disk first \citep{hallatt25}, we would not see this difference.

We tested the effect of external irradiation with a high-$\alpha$ model exposed to an isotropic external UV field of $10^6$ times the interstellar radiation field ($10^6$ G$_0$). The model was otherwise identical to the fiducial high-$\alpha$ model. This field is the strongest field modeled by \citet{calahan25external} and the weakest that \citet{hallatt25} predict for the birth clusters of thick-disk stars. The field removed the CO ice everywhere and more than half of the water ice at 30 au, but left the solids inside 3 au unchanged. Between 2 and 10 au, the ice-to-dust mass ratio was 0.60 compared to 0.63 without the field. The total solid mass beyond the water snowline fell from 38 to 29~M$_\oplus$. This is the solid mass of the scaled-solar disk without the field. We did not run a scaled-solar disk with the field, so we cannot say how much of the gain in total solid mass remains. The ice enrichment of the inner disk survives as long as the inner disk does.

Current samples already hint that metal-poor hosts are $\alpha$-enhanced \citep{adibekyan12a, adibekyan12b, rodriguezmartinez26}. The giant planets that \textit{Gaia} Data Release 4 (DR4) and the \textit{Nancy Grace Roman Space Telescope} are expected to find around stars with measured \afe\ can be used to test this prediction.

\subsection{Planet compositions} \label{sec:co}

For the same mass of accreted dust, a planet around a high-$\alpha$ host receives 2.8$\times$ the ice of a planet around a scaled-solar host, and 1.7$\times$ that of a planet around a low-$\alpha$ host at the same \feh. These factors are for O inherited as water and for dust that follows Fe. The planet should then have more O relative to its refractory elements than a planet built from scaled-solar solids.

Stoichiometric models of planetary building blocks predict the same trend, with a higher water content around thick-disk stars than around thin-disk stars at low metallicity \citep{santos17, cabral19, cabral23}. In our models, the fraction of this ice that is water depends on whether the O is inherited as water.

The $\alpha$-enhancement also lowers the elemental \coratio\ of the volatiles (Table~\ref{tab:models}). A giant planet most likely forms beyond the water snowline, where the gas-phase \coratio\ is close to 1 in every model and the difference between the models is carried by the ice (Section~\ref{sec:alpha}). The \coratio\ of a planet therefore depends on how much ice it accretes. If the O is inherited as water, the ice is poor in C, with a \coratio\ of 0.03. If the O starts as atoms, most of the C beyond the snowline is in \cotwo\ ice, and the \coratio\ of the ice is 0.26 (Table~\ref{tab:outputs}). These values include only the volatile C and O that our network follows. The O in silicates and the C in refractory grains would shift the absolute \coratio\ of a planet that accretes solids. A planet enriched by solids would be enhanced in O if the O is inherited as water, and in both C and O if it starts as atoms. Transmission spectra from the James Webb Space Telescope (JWST) now constrain the \coratio\ of a single hot Jupiter to a precision of about 0.1 to 0.15 \citep{lueber24, savel26}, with model-dependent systematics of similar size \citep{alderson23, rustamkulov23}. The difference in elemental \coratio\ between the low-$\alpha$ and high-$\alpha$ disks is comparable to that precision. A sample of hosts from both sequences would be needed to test it.

\section{Summary} \label{sec:summary}

We used the thermochemical code DALI to follow the O and C in a protoplanetary disk at \feh\ $=-0.5$ with scaled-solar, low-$\alpha$, and high-$\alpha$ compositions. In each model, we kept the disk structure the same so that only the composition changed. Our main results are as follows:

\begin{enumerate}
\item Scaling every element down with Fe lowered the water vapor and water ice by the same factor. The water ice fraction of the solids between 2 and 10 au stayed the same as in a solar disk at 15\%.

\item When we enhanced the starting $\alpha$ abundance to the median of the high-$\alpha$ pattern observed in APOGEE \citep{abdurrouf22}, the ice-to-dust mass ratio of the solids between 2 and 10 au rose from 0.23 to 0.63, and the solid mass beyond the water snowline rose by 30\%. The ratio was 0.65 when the excess O started as atoms instead of water, and 0.44 when the dust mass followed the refractory elements.

\item The composition of the added ice depended on the initial carrier of the excess O. When the O was inherited as water, the water ice fraction of the solids rose from 15\% to 36\%, and to 24\% for the low-$\alpha$ pattern. When the O started as atoms, most of the added ice was \cotwo, and the water ice fraction was 17\%.

\item The elemental \coratio\ of the volatiles dropped from 0.46 in the scaled-solar disk to 0.34 and 0.22 in the low-$\alpha$ and high-$\alpha$ disks. Beyond the water snowline, the gas-phase \coratio\ was close to 1 in every model, and the \coratio\ of the ice fell from 0.08 to 0.03.
\end{enumerate}

If ice-rich grains stick together more easily near the snowline, the added ice may help cores form in metal-poor disks. The occurrence of giant planets around the two sequences, which \textit{Gaia} DR4 will begin to measure, can test this. Planets that accrete these solids may be enriched in volatiles relative to refractories. The water enhancement assumes that the excess O is inherited as water, as it is in nearby systems \citep{cleeves14, tobin23}. A measurement of \cotwo-rich solids around $\alpha$-enhanced stars would indicate that this inheritance does not hold at low metallicity.

Stars forming at the peak of Galactic star formation were exposed to radiation fields intense enough to photoevaporate their disks within 0.2 to 0.5 Myr \citep{hallatt25}, and strong external UV radiation heats a disk so that less of it is cold enough for molecules to freeze out \citep{calahan25external}. In our test at $10^6$ G$_0$, the ice enrichment inside 3 au was unchanged, while the total solid mass fell to that of the scaled-solar disk without the field (Section~\ref{sec:occurrence}). Our models compute the chemistry in each cell with no radial or vertical transport and with grains of fixed size, settling, and mineralogy \citep{bruderer12, bruderer13}. Dust evolution models that include growth and drift are needed to follow how the ice-rich solids grow into cores. The chemical initial conditions of a metal-poor, $\alpha$-enhanced cloud are unknown. Measurements of ices in metal-poor star-forming regions would constrain them.

\begin{acknowledgments}

The authors thank Josh Simon for his helpful discussion on thick-disk exoplanet atmospheres, and Elisabeth Newton for valuable discussions on the occurrence of giant planets at high-$\alpha$. JAR is supported by the National Science Foundation Graduate Research Fellowship under Grant No. DGE 2140743. Any opinions, findings, and conclusions or recommendations expressed in this material are those of the author(s) and do not necessarily reflect the views of the National Science Foundation. This work is also supported by the Simons Foundation International, Ltd., through the Simons Investigators in Astrophysics program (Awards SFI-MPS-SIAP-00017352 and MPS-SIAP-00686302)

\end{acknowledgments}

\software{DALI \citep{bruderer12, bruderer13}, numpy, pandas, matplotlib, astropy}

\appendix

\section{Sensitivity tests} \label{app:sensitivity}

This appendix describes the three tests of Section~\ref{sec:alpha}. The irradiated model is described in Section~\ref{sec:occurrence}. The initial abundances and the outputs of each model are listed in the lower halves of Tables~\ref{tab:models} and \ref{tab:outputs}.

\textit{Inheritance of the excess O.} In the fiducial models, the O added by the $\alpha$-enhancement started as \water. We reran the low-$\alpha$ and high-$\alpha$ models with this O started as atoms and with every other initial abundance unchanged (Table~\ref{tab:models}). The atomic O then oxidized most of the CO into \cotwo, which froze out as ice. In the high-$\alpha$ model, the water ice fraction was 17\% instead of 36\%, the \cotwo\ ice fraction was 22\% instead of 3\%, and the water ice column was 1.6$\times$ the scaled-solar value instead of 3.2$\times$. In the low-$\alpha$ model, the water ice fraction was 15\%, the same as in the scaled-solar model, and the \cotwo\ ice fraction was 18\%. The total ice fraction of the high-$\alpha$ solids was 39\% in both cases, twice the 19\% of the scaled-solar model. Inside the snowline, the gas-phase \coratio\ was the same in both cases, but the water vapor was lower with the atomic start, at 1.9$\times$ the scaled-solar value instead of 3.1$\times$. For the low-$\alpha$ model, the total ice fraction is higher with the atomic start, at 33\% compared to 27\%.

\textit{C abundance.} The initial conditions assign 12 O atoms to every 11 C atoms through CO and \cotwo, so the initial \water\ of a model is its O minus 1.1 times its C. We reran the high-$\alpha$ model with \cfe\ $=+0.1$, the offset found in dwarf stars (Section~\ref{sec:abundances}). The water ice column fell by 8\%, the water ice fraction fell from 36\% to 34\%, and the input \coratio\ rose from 0.22 to 0.28. The \coratio\ remains below the scaled-solar value of 0.46, and the water ice fraction remains above the 15\% of the scaled-solar model.

\textit{Dust mass.} When the dust mass followed the refractory elements instead of Fe (Section~\ref{sec:abundances}), the high-$\alpha$ disk had 44\% more dust. The water ice was unchanged, so the water ice fraction of the solids fell from 36\% to 28\%. With the \cfe\ offset as well, the dust mass was 53\% higher than in the scaled-solar model, and the water ice fraction was 25\%. Both values are above the 15\% of the scaled-solar model.

\section{Abundance maps} \label{app:maps}

\begin{figure*}[t]
\centering
\includegraphics[width=\textwidth]{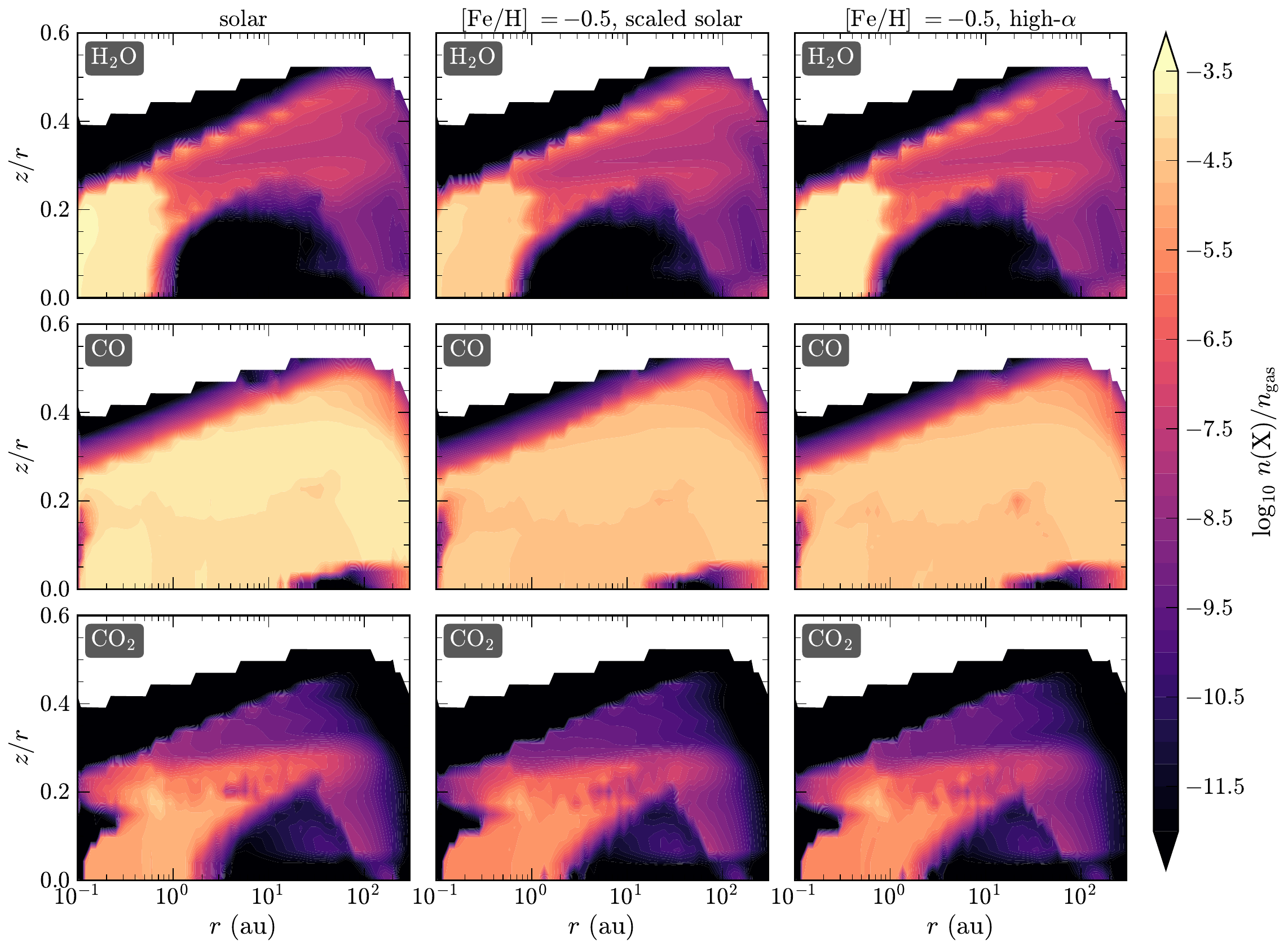}
\caption{Gas-phase abundance of (top to bottom) \water, CO, and \cotwo\ relative to the total gas density, as a function of radius and height, for (left to right) the solar model and the scaled-solar and high-$\alpha$ models at \feh\ $=-0.5$, all at 1 Myr.}
\label{fig:maps}
\end{figure*}

Figure~\ref{fig:maps} shows the gas-phase abundances of \water, CO, and \cotwo\ through the disk for the solar model and the scaled-solar and high-$\alpha$ models at \feh\ $=-0.5$. The three species freeze out in the order their binding energies dictate, \water\ beyond 0.56 au, \cotwo\ beyond 1.5 to 1.8 au, and CO only beyond 12 to 15 au at the midplane, and the freeze-out boundaries of the two \feh\ $=-0.5$ models coincide because they share the same dust and therefore the same temperature structure. What changes between the two is the abundance on either side of each boundary, which is the column-integrated result of Figures~\ref{fig:water} and \ref{fig:carbon}.

\bibliography{references}

\begin{thebibliography}{}
\expandafter\ifx\csname natexlab\endcsname\relax\def\natexlab#1{#1}\fi
\providecommand{\url}[1]{\href{#1}{#1}}
\providecommand{\dodoi}[1]{doi:~\href{http://doi.org/#1}{\nolinkurl{#1}}}
\providecommand{\doeprint}[1]{\href{http://ascl.net/#1}{\nolinkurl{http://ascl.net/#1}}}
\providecommand{\doarXiv}[1]{\href{https://arxiv.org/abs/#1}{\nolinkurl{https://arxiv.org/abs/#1}}}

\bibitem[{ {Abdurro'uf} {et~al.}(2022){Abdurro'uf}, {Accetta}, {Aerts}, {Silva
  Aguirre}, {Ahumada}, {Ajgaonkar}, {Filiz Ak}, {Alam}, {Allende Prieto},
  {Almeida}, {Anders}, {Anderson}, {Andrews}, {Anguiano}, {Aquino-Ort{\'\i}z},
  {Arag{\'o}n-Salamanca}, {Argudo-Fern{\'a}ndez}, {Ata}, {Aubert},
  {Avila-Reese}, {Badenes}, {Barb{\'a}}, {Barger}, {Barrera-Ballesteros},
  {Beaton}, {Beers}, {Belfiore}, {Bender}, {Bernardi}, {Bershady}, {Beutler},
  {Moni Bidin}, {Bird}, {Bizyaev}, {Blanc}, {Blanton}, {Boardman}, {Bolton},
  {Boquien}, {Borissova}, {Bovy}, {Brandt}, {Brown}, {Brownstein}, {Brusa},
  {Buchner}, {Bundy}, {Burchett}, {Bureau}, {Burgasser}, {Cabang}, {Campbell},
  {Cappellari}, {Carlberg}, {Carneiro Wanderley}, {Carrera}, {Cash}, {Chen},
  {Chen}, {Cherinka}, {Chiappini}, {Choi}, {Chojnowski}, {Chung}, {Clerc},
  {Cohen}, {Comerford}, {Comparat}, {da Costa}, {Covey}, {Crane},
  {Cruz-Gonzalez}, {Culhane}, {Cunha}, {Dai}, {Damke}, {Darling}, {Davidson},
  {Davies}, {Dawson}, {De Lee}, {Diamond-Stanic}, {Cano-D{\'\i}az},
  {Dom{\'\i}nguez S{\'a}nchez}, {Donor}, {Duckworth}, {Dwelly}, {Eisenstein},
  {Elsworth}, {Emsellem}, {Eracleous}, {Escoffier}, {Fan}, {Farr}, {Feng},
  {Fern{\'a}ndez-Trincado}, {Feuillet}, {Filipp}, {Fillingham}, {Frinchaboy},
  {Fromenteau}, {Galbany}, {Garc{\'\i}a}, {Garc{\'\i}a-Hern{\'a}ndez}, {Ge},
  {Geisler}, {Gelfand}, {G{\'e}ron}, {Gibson}, {Goddy}, {Godoy-Rivera},
  {Grabowski}, {Green}, {Greener}, {Grier}, {Griffith}, {Guo}, {Guy},
  {Hadjara}, {Harding}, {Hasselquist}, {Hayes}, {Hearty}, {Hern{\'a}ndez},
  {Hill}, {Hogg}, {Holtzman}, {Horta}, {Hsieh}, {Hsu}, {Hsu}, {Huber},
  {Huertas-Company}, {Hutchinson}, {Hwang}, {Ibarra-Medel}, {Ider Chitham},
  {Ilha}, {Imig}, {Jaekle}, {Jayasinghe}, {Ji}, {Johnson}, {Jones},
  {J{\"o}nsson}, {Katkov}, {Khalatyan}, {Kinemuchi}, {Kisku}, {Knapen},
  {Kneib}, {Kollmeier}, {Kong}, {Kounkel}, {Kreckel}, {Krishnarao}, {Lacerna},
  {Lane}, {Langgin}, {Lavender}, {Law}, {Lazarz}, {Leung}, {Leung}, {Lewis},
  {Li}, {Li}, {Lian}, {Liang}, {Lin}, {Lin}, {Lin}, {Lintott}, {Long},
  {Longa-Pe{\~n}a}, {L{\'o}pez-Cob{\'a}}, {Lu}, {Lundgren}, {Luo}, {Mackereth},
  {de la Macorra}, {Mahadevan}, {Majewski}, {Manchado}, {Mandeville},
  {Maraston}, {Margalef-Bentabol}, {Masseron}, {Masters}, {Mathur}, {McDermid},
  {Mckay}, {Merloni}, {Merrifield}, {Meszaros}, {Miglio}, {Di Mille},
  {Minniti}, {Minsley}, {Monachesi}, {Moon}, {Mosser}, {Mulchaey}, {Muna},
  {Mu{\~n}oz}, {Myers}, {Myers}, {Nadathur}, {Nair}, {Nandra}, {Neumann},
  {Newman}, {Nidever}, {Nikakhtar}, {Nitschelm}, {O'Connell},
  {Garma-Oehmichen}, {Souza de Oliveira}, {Olney}, {Oravetz},
  {Ortigoza-Urdaneta}, {Osorio}, {Otter}, {Pace}, {Padilla}, {Pan}, {Pan},
  {Parikh}, {Parker}, {Peirani}, {Pe{\~n}a Ram{\'\i}rez}, {Penny}, {Percival},
  {Perez-Fournon}, {Pinsonneault}, {Poidevin}, {Poovelil}, {Price-Whelan},
  {Queiroz}, {Raddick}, {Ray}, {Rembold}, {Riddle}, {Riffel}, {Riffel}, {Rix},
  {Robin}, {Rodr{\'\i}guez-Puebla}, {Roman-Lopes}, {Rom{\'a}n-Z{\'u}{\~n}iga},
  {Rose}, {Ross}, {Rossi}, {Rubin}, {Salvato}, {S{\'a}nchez},
  {S{\'a}nchez-Gallego}, {Sanderson}, {Santana Rojas}, {Sarceno}, {Sarmiento},
  {Sayres}, {Sazonova}, {Schaefer}, {Schiavon}, {Schlegel}, {Schneider},
  {Schultheis}, {Schwope}, {Serenelli}, {Serna}, {Shao}, {Shapiro}, {Sharma},
  {Shen}, {Shetrone}, {Shu}, {Simon}, {Skrutskie}, {Smethurst}, {Smith},
  {Sobeck}, {Spoo}, {Sprague}, {Stark}, {Stassun}, {Steinmetz}, {Stello},
  {Stone-Martinez}, {Storchi-Bergmann}, {Stringfellow}, {Stutz}, {Su},
  {Taghizadeh-Popp}, {Talbot}, {Tayar}, {Telles}, {Teske}, {Thakar},
  {Theissen}, {Tkachenko}, {Thomas}, {Tojeiro}, {Hernandez Toledo}, {Troup},
  {Trump}, {Trussler}, {Turner}, {Tuttle}, {Unda-Sanzana}, {V{\'a}zquez-Mata},
  {Valentini}, {Valenzuela}, {Vargas-Gonz{\'a}lez}, {Vargas-Maga{\~n}a}, {Vera
  Alfaro}, {Villanova}, {Vincenzo}, {Wake}, {Warfield}, {Washington}, {Weaver},
  {Weijmans}, {Weinberg}, {Weiss}, {Westfall}, {Wild}, {Wilde}, {Wilson},
  {Wilson}, {Wilson}, {Wolf}, {Wood-Vasey}, {Yan}, {Zamora}, {Zasowski},
  {Zhang}, {Zhao}, {Zheng}, {Zheng}, \& {Zhu}}]{abdurrouf22}
{Abdurro'uf}, {Accetta}, K., {Aerts}, C., {et~al.} 2022, \bibinfo{title}{{The
  Seventeenth Data Release of the Sloan Digital Sky Surveys: Complete Release
  of MaNGA, MaStar, and APOGEE-2 Data},} \apjs, 259, 35,
  \dodoi{10.3847/1538-4365/ac4414}

\bibitem[{J. {Adams Redai} {et~al.}(2026){Adams Redai}, {Chandra}, {Yee},
  {DiTomasso}, {Andrews}, {{\"O}berg}, {Charbonneau}, {Woody}, {Latham},
  {Bieryla}, {Quinn}, {Carmichael}, {Hsu}, {Vowell}, {Wang}, {Zieba}, {Benni},
  {Collins}, {Ciardi}, {van Eyken}, {Fong}, {Lund}, \&
  {Tatarnikov}}]{adamsredai26}
{Adams Redai}, J., {Chandra}, V., {Yee}, S.~W., {et~al.} 2026,
  \bibinfo{title}{{An Ancient Brown Dwarf Transiting a Metal-poor Thick-disk
  Star},} \apjl, 1002, L41, \dodoi{10.3847/2041-8213/ae4ec5}

\bibitem[{V.~Z. {Adibekyan} {et~al.}(2012{\natexlab{a}}){Adibekyan}, {Delgado
  Mena}, {Sousa}, {Santos}, {Israelian}, {Gonz{\'a}lez Hern{\'a}ndez}, {Mayor},
  \& {Hakobyan}}]{adibekyan12b}
{Adibekyan}, V.~Z., {Delgado Mena}, E., {Sousa}, S.~G., {et~al.}
  2012{\natexlab{a}}, \bibinfo{title}{{Exploring the $\alpha$-enhancement of
  metal-poor planet-hosting stars. The Kepler and HARPS samples},} \aap, 547,
  A36, \dodoi{10.1051/0004-6361/201220167}

\bibitem[{V.~Z. {Adibekyan} {et~al.}(2012{\natexlab{b}}){Adibekyan}, {Santos},
  {Sousa}, {Israelian}, {Delgado Mena}, {Gonz{\'a}lez Hern{\'a}ndez}, {Mayor},
  {Lovis}, \& {Udry}}]{adibekyan12a}
{Adibekyan}, V.~Z., {Santos}, N.~C., {Sousa}, S.~G., {et~al.}
  2012{\natexlab{b}}, \bibinfo{title}{{Overabundance of $\alpha$-elements in
  exoplanet-hosting stars},} \aap, 543, A89,
  \dodoi{10.1051/0004-6361/201219564}

\bibitem[{L. {Alderson} {et~al.}(2023){Alderson}, {Wakeford}, {Alam},
  {Batalha}, {Lothringer}, {Adams Redai}, {Barat}, {Brande}, {Damiano},
  {Daylan}, {Espinoza}, {Flagg}, {Goyal}, {Grant}, {Hu}, {Inglis}, {Lee},
  {Mikal-Evans}, {Ramos-Rosado}, {Roy}, {Wallack}, {Batalha}, {Bean},
  {Benneke}, {Berta-Thompson}, {Carter}, {Changeat}, {Col{\'o}n}, {Crossfield},
  {D{\'e}sert}, {Foreman-Mackey}, {Gibson}, {Kreidberg}, {Line},
  {L{\'o}pez-Morales}, {Molaverdikhani}, {Moran}, {Morello}, {Moses},
  {Mukherjee}, {Schlawin}, {Sing}, {Stevenson}, {Taylor}, {Aggarwal}, {Ahrer},
  {Allen}, {Barstow}, {Bell}, {Blecic}, {Casewell}, {Chubb}, {Crouzet},
  {Cubillos}, {Decin}, {Feinstein}, {Fortney}, {Harrington}, {Heng}, {Iro},
  {Kempton}, {Kirk}, {Knutson}, {Krick}, {Leconte}, {Lendl}, {MacDonald},
  {Mancini}, {Mansfield}, {May}, {Mayne}, {Miguel}, {Nikolov}, {Ohno}, {Palle},
  {Parmentier}, {Petit dit de la Roche}, {Piaulet}, {Powell}, {Rackham},
  {Redfield}, {Rogers}, {Rustamkulov}, {Tan}, {Tremblin}, {Tsai}, {Turner}, {de
  Val-Borro}, {Venot}, {Welbanks}, {Wheatley}, \& {Zhang}}]{alderson23}
{Alderson}, L., {Wakeford}, H.~R., {Alam}, M.~K., {et~al.} 2023,
  \bibinfo{title}{{Early Release Science of the exoplanet WASP-39b with JWST
  NIRSpec G395H},} \nat, 614, 664, \dodoi{10.1038/s41586-022-05591-3}

\bibitem[{A.~M. {Amarsi} {et~al.}(2019){Amarsi}, {Nissen}, \&
  {Sk{\'u}lad{\'o}ttir}}]{amarsi19}
{Amarsi}, A.~M., {Nissen}, P.~E., \& {Sk{\'u}lad{\'o}ttir}, {\'A}. 2019,
  \bibinfo{title}{{Carbon, oxygen, and iron abundances in disk and halo stars.
  Implications of 3D non-LTE spectral line formation},} \aap, 630, A104,
  \dodoi{10.1051/0004-6361/201936265}

\bibitem[{D.~R. {Anderson} {et~al.}(2014){Anderson}, {Brown}, {Collier
  Cameron}, {Delrez}, {Fumel}, {Gillon}, {Hellier}, {Jehin}, {Lendl}, {Maxted},
  {Neveu-VanMalle}, {Pepe}, {Pollacco}, {Queloz}, {Rojo}, {Segransan},
  {Serenelli}, {Smalley}, {Smith}, {Southworth}, {Triaud}, {Turner}, {Udry}, \&
  {West}}]{anderson14}
{Anderson}, D.~R., {Brown}, D.~J.~A., {Collier Cameron}, A., {et~al.} 2014,
  \bibinfo{title}{{Six newly-discovered hot Jupiters transiting F/G stars:
  WASP-87b, WASP-108b, WASP-109b, WASP-110b, WASP-111b \& WASP-112b},} arXiv
  e-prints, arXiv:1410.3449, \dodoi{10.48550/arXiv.1410.3449}

\bibitem[{S.~M. {Andrews} {et~al.}(2009){Andrews}, {Wilner}, {Hughes}, {Qi}, \&
  {Dullemond}}]{andrews09}
{Andrews}, S.~M., {Wilner}, D.~J., {Hughes}, A.~M., {Qi}, C., \& {Dullemond},
  C.~P. 2009, \bibinfo{title}{{Protoplanetary Disk Structures in Ophiuchus},}
  \apj, 700, 1502, \dodoi{10.1088/0004-637X/700/2/1502}

\bibitem[{V. {Belokurov} \& A. {Kravtsov}(2022){Belokurov} \&
  {Kravtsov}}]{belokurov22}
{Belokurov}, V., \& {Kravtsov}, A. 2022, \bibinfo{title}{{From dawn till disc:
  Milky Way's turbulent youth revealed by the APOGEE+Gaia data},} \mnras, 514,
  689, \dodoi{10.1093/mnras/stac1267}

\bibitem[{B. {Bitsch} \& C. {Battistini}(2020){Bitsch} \&
  {Battistini}}]{bitsch20}
{Bitsch}, B., \& {Battistini}, C. 2020, \bibinfo{title}{{Influence of sub- and
  super-solar metallicities on the composition of solid planetary building
  blocks},} \aap, 633, A10, \dodoi{10.1051/0004-6361/201936463}

\bibitem[{B. {Bitsch} {et~al.}(2015){Bitsch}, {Johansen}, {Lambrechts}, \&
  {Morbidelli}}]{bitsch15}
{Bitsch}, B., {Johansen}, A., {Lambrechts}, M., \& {Morbidelli}, A. 2015,
  \bibinfo{title}{{The structure of protoplanetary discs around evolving young
  stars},} \aap, 575, A28, \dodoi{10.1051/0004-6361/201424964}

\bibitem[{A.~C.~A. {Boogert} {et~al.}(2015){Boogert}, {Gerakines}, \&
  {Whittet}}]{boogert15}
{Boogert}, A.~C.~A., {Gerakines}, P.~A., \& {Whittet}, D. C.~B. 2015,
  \bibinfo{title}{{Observations of the Icy Universe},} \araa, 53, 541,
  \dodoi{10.1146/annurev-astro-082214-122348}

\bibitem[{A.~D. {Bosman} {et~al.}(2018){Bosman}, {Walsh}, \& {van
  Dishoeck}}]{bosman18}
{Bosman}, A.~D., {Walsh}, C., \& {van Dishoeck}, E.~F. 2018,
  \bibinfo{title}{{CO destruction in protoplanetary disk midplanes: Inside
  versus outside the CO snow surface},} \aap, 618, A182,
  \dodoi{10.1051/0004-6361/201833497}

\bibitem[{S. {Bruderer}(2013){Bruderer}}]{bruderer13}
{Bruderer}, S. 2013, \bibinfo{title}{{Survival of molecular gas in cavities of
  transition disks. I. CO},} \aap, 559, A46,
  \dodoi{10.1051/0004-6361/201321171}

\bibitem[{S. {Bruderer} {et~al.}(2012){Bruderer}, {van Dishoeck}, {Doty}, \&
  {Herczeg}}]{bruderer12}
{Bruderer}, S., {van Dishoeck}, E.~F., {Doty}, S.~D., \& {Herczeg}, G.~J. 2012,
  \bibinfo{title}{{The warm gas atmosphere of the HD 100546 disk seen by
  Herschel. Evidence of a gas-rich, carbon-poor atmosphere?},} \aap, 541, A91,
  \dodoi{10.1051/0004-6361/201118218}

\bibitem[{N. {Cabral} {et~al.}(2023){Cabral}, {Guilbert-Lepoutre}, {Bitsch},
  {Lagarde}, \& {Diakite}}]{cabral23}
{Cabral}, N., {Guilbert-Lepoutre}, A., {Bitsch}, B., {Lagarde}, N., \&
  {Diakite}, S. 2023, \bibinfo{title}{{How the origin of stars in the Galaxy
  impacts the composition of planetary building blocks},} \aap, 673, A117,
  \dodoi{10.1051/0004-6361/202243882}

\bibitem[{N. {Cabral} {et~al.}(2019){Cabral}, {Lagarde}, {Reyl{\'e}},
  {Guilbert-Lepoutre}, \& {Robin}}]{cabral19}
{Cabral}, N., {Lagarde}, N., {Reyl{\'e}}, C., {Guilbert-Lepoutre}, A., \&
  {Robin}, A.~C. 2019, \bibinfo{title}{{Chemical composition of planet building
  blocks as predicted by stellar population synthesis},} \aap, 622, A49,
  \dodoi{10.1051/0004-6361/201833750}

\bibitem[{J.~K. {Calahan} {et~al.}(2025){Calahan}, {{\"O}berg}, \&
  {Booth}}]{calahan25external}
{Calahan}, J.~K., {{\"O}berg}, K., \& {Booth}, A. 2025, \bibinfo{title}{{The
  Impact of External Radiation on the Inner Disk Chemistry of Planet
  Formation},} \apj, 991, 94, \dodoi{10.3847/1538-4357/adfa09}

\bibitem[{J.~K. {Calahan} {et~al.}(2026){Calahan}, {Dziire}, {{\"O}berg},
  {Banzatti}, {Cleeves}, {Alarc{\'o}n}, {Blake}, {Colmenares},
  {Gonz{\'a}lez-Ruilova}, {Gupta}, {Hern{\'a}ndez-Vera}, {Kaeufer}, {Krijt},
  {Law}, {Molyarova}, \& {Williams}}]{calahan26}
{Calahan}, J.~K., {Dziire}, T., {{\"O}berg}, K., {et~al.} 2026,
  \bibinfo{title}{{JWST-DECO: The Impact of Accretion on Mid-infrared
  Observable Water in Planet-forming Disks},} \apj, 1004, 213,
  \dodoi{10.3847/1538-4357/ae707a}

\bibitem[{V. {Chandra} {et~al.}(2024){Chandra}, {Semenov}, {Rix}, {Conroy},
  {Bonaca}, {Naidu}, {Andrae}, {Li}, \& {Hernquist}}]{chandra24}
{Chandra}, V., {Semenov}, V.~A., {Rix}, H.-W., {et~al.} 2024,
  \bibinfo{title}{{The Three-phase Evolution of the Milky Way},} \apj, 972,
  112, \dodoi{10.3847/1538-4357/ad5b60}

\bibitem[{L.~I. {Cleeves} {et~al.}(2014){Cleeves}, {Bergin}, {Alexander}, {Du},
  {Graninger}, {{\"O}berg}, \& {Harries}}]{cleeves14}
{Cleeves}, L.~I., {Bergin}, E.~A., {Alexander}, C. M.~O., {et~al.} 2014,
  \bibinfo{title}{{The ancient heritage of water ice in the solar system},}
  Science, 345, 1590, \dodoi{10.1126/science.1258055}

\bibitem[{J.~N. {Connelly} {et~al.}(2012){Connelly}, {Bizzarro}, {Krot},
  {Nordlund}, {Wielandt}, \& {Ivanova}}]{connelly12}
{Connelly}, J.~N., {Bizzarro}, M., {Krot}, A.~N., {et~al.} 2012,
  \bibinfo{title}{{The Absolute Chronology and Thermal Processing of Solids in
  the Solar Protoplanetary Disk},} Science, 338, 651,
  \dodoi{10.1126/science.1226919}

\bibitem[{P. {D'Alessio} {et~al.}(1998){D'Alessio}, {Cant{\'o}}, {Calvet}, \&
  {Lizano}}]{dalessio98}
{D'Alessio}, P., {Cant{\'o}}, J., {Calvet}, N., \& {Lizano}, S. 1998,
  \bibinfo{title}{{Accretion Disks around Young Objects. I. The Detailed
  Vertical Structure},} \apj, 500, 411, \dodoi{10.1086/305702}

\bibitem[{E. {Delgado Mena} {et~al.}(2021){Delgado Mena}, {Adibekyan},
  {Santos}, {Tsantaki}, {Gonz{\'a}lez Hern{\'a}ndez}, {Sousa}, \& {Bertr{\'a}n
  de Lis}}]{delgadomena21}
{Delgado Mena}, E., {Adibekyan}, V., {Santos}, N.~C., {et~al.} 2021,
  \bibinfo{title}{{Chemical abundances of 1111 FGK stars from the HARPS GTO
  planet search program. IV. Carbon and C/O ratios for Galactic stellar
  populations and planet hosts},} \aap, 655, A99,
  \dodoi{10.1051/0004-6361/202141588}

\bibitem[{V. {DiTomasso} {et~al.}(2026){DiTomasso}, {Yee}, {Rodriguez
  Martinez}, {Pass}, {Cargile}, {Charbonneau}, {Vanderburg}, {Latham}, \&
  {Chandra}}]{2026arXiv261022254D}
{DiTomasso}, V., {Yee}, S.~W., {Rodriguez Martinez}, R., {et~al.} 2026,
  \bibinfo{title}{{A Sample of Thick-Disk Stars Hosting Hot Jupiters},} arXiv
  e-prints, arXiv:2610.22254, \dodoi{10.48550/arXiv.2610.22254}

\bibitem[{J. {Dr{\k{a}}{\.z}kowska} \& Y. {Alibert}(2017){Dr{\k{a}}{\.z}kowska}
  \& {Alibert}}]{drazkowska17}
{Dr{\k{a}}{\.z}kowska}, J., \& {Alibert}, Y. 2017,
  \bibinfo{title}{{Planetesimal formation starts at the snow line},} \aap, 608,
  A92, \dodoi{10.1051/0004-6361/201731491}

\bibitem[{F. {Du} \& E.~A. {Bergin}(2014){Du} \& {Bergin}}]{du14}
{Du}, F., \& {Bergin}, E.~A. 2014, \bibinfo{title}{{Water Vapor Distribution in
  Protoplanetary Disks},} \apj, 792, 2, \dodoi{10.1088/0004-637X/792/1/2}

\bibitem[{C. {Eistrup} {et~al.}(2016){Eistrup}, {Walsh}, \& {van
  Dishoeck}}]{eistrup16}
{Eistrup}, C., {Walsh}, C., \& {van Dishoeck}, E.~F. 2016,
  \bibinfo{title}{{Setting the volatile composition of (exo)planet-building
  material. Does chemical evolution in disk midplanes matter?},} \aap, 595,
  A83, \dodoi{10.1051/0004-6361/201628509}

\bibitem[{T. {Ferreira} {et~al.}(2026){Ferreira}, {Yana Galarza}, {Reggiani},
  {Boley}, {Winnick}, {Simon}, {Teske}, {Martioli}, {Jofr{\'e}},
  {Loaiza-Tacuri}, {Gaibor}, {Shectman}, {Butler}, {Crane}, {Thompson},
  {Bieryla}, {Latham}, \& {Ziegler}}]{ferreira26}
{Ferreira}, T., {Yana Galarza}, J., {Reggiani}, H., {et~al.} 2026,
  \bibinfo{title}{{Giant Planets and Eccentric Orbits are Common around
  Galactic Thick Disk Stars},} \aj, 172, 211, \dodoi{10.3847/1538-3881/ae9caa}

\bibitem[{D.~A. {Fischer} \& J. {Valenti}(2005){Fischer} \&
  {Valenti}}]{fischer05}
{Fischer}, D.~A., \& {Valenti}, J. 2005, \bibinfo{title}{{The
  Planet-Metallicity Correlation},} \apj, 622, 1102, \dodoi{10.1086/428383}

\bibitem[{M. {Franchini} {et~al.}(2020){Franchini}, {Morossi}, {Di
  Marcantonio}, {Chavez}, {Adibekyan}, {Bayo}, {Bensby}, {Bragaglia}, {Calura},
  {Duffau}, {Gonneau}, {Heiter}, {Kordopatis}, {Romano}, {Sbordone},
  {Smiljanic}, {Tautvai{\v{s}}ien{\.e}}, {Van der Swaelmen}, {Delgado Mena},
  {Gilmore}, {Randich}, {Carraro}, {Hourihane}, {Magrini}, {Morbidelli},
  {Sousa}, \& {Worley}}]{franchini20}
{Franchini}, M., {Morossi}, C., {Di Marcantonio}, P., {et~al.} 2020,
  \bibinfo{title}{{The Gaia-ESO Survey: Carbon Abundance in the Galactic Thin
  and Thick Disks},} \apj, 888, 55, \dodoi{10.3847/1538-4357/ab5dc4}

\bibitem[{E.~J. {Griffith} {et~al.}(2022){Griffith}, {Weinberg}, {Buder},
  {Johnson}, {Johnson}, \& {Vincenzo}}]{griffith22}
{Griffith}, E.~J., {Weinberg}, D.~H., {Buder}, S., {et~al.} 2022,
  \bibinfo{title}{{Residual Abundances in GALAH DR3: Implications for
  Nucleosynthesis and Identification of Unique Stellar Populations},} \apj,
  931, 23, \dodoi{10.3847/1538-4357/ac5826}

\bibitem[{B. {Gundlach} \& J. {Blum}(2015){Gundlach} \& {Blum}}]{gundlach15}
{Gundlach}, B., \& {Blum}, J. 2015, \bibinfo{title}{{The Stickiness of
  Micrometer-sized Water-ice Particles},} \apj, 798, 34,
  \dodoi{10.1088/0004-637X/798/1/34}

\bibitem[{T. {Hallatt} \& E.~J. {Lee}(2025){Hallatt} \& {Lee}}]{hallatt25}
{Hallatt}, T., \& {Lee}, E.~J. 2025, \bibinfo{title}{{On the Formation of
  Planets in the Milky Way's Thick Disk},} \apj, 979, 120,
  \dodoi{10.3847/1538-4357/ad9aa1}

\bibitem[{L. {Hartmann} {et~al.}(1998){Hartmann}, {Calvet}, {Gullbring}, \&
  {D'Alessio}}]{hartmann98}
{Hartmann}, L., {Calvet}, N., {Gullbring}, E., \& {D'Alessio}, P. 1998,
  \bibinfo{title}{{Accretion and the Evolution of T Tauri Disks},} \apj, 495,
  385, \dodoi{10.1086/305277}

\bibitem[{M. {Haywood} {et~al.}(2013){Haywood}, {Di Matteo}, {Lehnert}, {Katz},
  \& {G{\'o}mez}}]{haywood13}
{Haywood}, M., {Di Matteo}, P., {Lehnert}, M.~D., {Katz}, D., \& {G{\'o}mez},
  A. 2013, \bibinfo{title}{{The age structure of stellar populations in the
  solar vicinity. Clues of a two-phase formation history of the Milky Way
  disk},} \aap, 560, A109, \dodoi{10.1051/0004-6361/201321397}

\bibitem[{M. {Haywood} {et~al.}(2016){Haywood}, {Lehnert}, {Di Matteo},
  {Snaith}, {Schultheis}, {Katz}, \& {G{\'o}mez}}]{haywood16}
{Haywood}, M., {Lehnert}, M.~D., {Di Matteo}, P., {et~al.} 2016,
  \bibinfo{title}{{When the Milky Way turned off the lights: APOGEE provides
  evidence of star formation quenching in our Galaxy},} \aap, 589, A66,
  \dodoi{10.1051/0004-6361/201527567}

\bibitem[{C. {Hellier} {et~al.}(2014){Hellier}, {Anderson}, {Collier Cameron},
  {Delrez}, {Gillon}, {Jehin}, {Lendl}, {Maxted}, {Pepe}, {Pollacco}, {Queloz},
  {S{\'e}gransan}, {Smalley}, {Smith}, {Southworth}, {Triaud}, {Udry}, \&
  {West}}]{hellier14}
{Hellier}, C., {Anderson}, D.~R., {Collier Cameron}, A., {et~al.} 2014,
  \bibinfo{title}{{Transiting hot Jupiters from WASP-South, Euler and TRAPPIST:
  WASP-95b to WASP-101b},} \mnras, 440, 1982, \dodoi{10.1093/mnras/stu410}

\bibitem[{S. {Ida} \& D.~N.~C. {Lin}(2004){Ida} \& {Lin}}]{ida04}
{Ida}, S., \& {Lin}, D.~N.~C. 2004, \bibinfo{title}{{Toward a Deterministic
  Model of Planetary Formation. II. The Formation and Retention of Gas Giant
  Planets around Stars with a Range of Metallicities},} \apj, 616, 567,
  \dodoi{10.1086/424830}

\bibitem[{A. {Johansen} \& M. {Lambrechts}(2017){Johansen} \&
  {Lambrechts}}]{johansen17}
{Johansen}, A., \& {Lambrechts}, M. 2017, \bibinfo{title}{{Forming Planets via
  Pebble Accretion},} Annual Review of Earth and Planetary Sciences, 45, 359,
  \dodoi{10.1146/annurev-earth-063016-020226}

\bibitem[{J.~A. {Johnson} {et~al.}(2010){Johnson}, {Aller}, {Howard}, \&
  {Crepp}}]{johnson10}
{Johnson}, J.~A., {Aller}, K.~M., {Howard}, A.~W., \& {Crepp}, J.~R. 2010,
  \bibinfo{title}{{Giant Planet Occurrence in the Stellar Mass-Metallicity
  Plane},} \pasp, 122, 905, \dodoi{10.1086/655775}

\bibitem[{C. {Kobayashi} {et~al.}(2020){Kobayashi}, {Karakas}, \&
  {Lugaro}}]{kobayashi20}
{Kobayashi}, C., {Karakas}, A.~I., \& {Lugaro}, M. 2020, \bibinfo{title}{{The
  Origin of Elements from Carbon to Uranium},} \apj, 900, 179,
  \dodoi{10.3847/1538-4357/abae65}

\bibitem[{M. {Lambrechts} \& A. {Johansen}(2014){Lambrechts} \&
  {Johansen}}]{lambrechts14}
{Lambrechts}, M., \& {Johansen}, A. 2014, \bibinfo{title}{{Forming the cores of
  giant planets from the radial pebble flux in protoplanetary discs},} \aap,
  572, A107, \dodoi{10.1051/0004-6361/201424343}

\bibitem[{A. {Lueber} {et~al.}(2024){Lueber}, {Novais}, {Fisher}, \&
  {Heng}}]{lueber24}
{Lueber}, A., {Novais}, A., {Fisher}, C., \& {Heng}, K. 2024,
  \bibinfo{title}{{Information content of JWST spectra of WASP-39b},} \aap,
  687, A110, \dodoi{10.1051/0004-6361/202348802}

\bibitem[{D. {Lynden-Bell} \& J.~E. {Pringle}(1974){Lynden-Bell} \&
  {Pringle}}]{lyndenbell74}
{Lynden-Bell}, D., \& {Pringle}, J.~E. 1974, \bibinfo{title}{{The Evolution of
  Viscous Discs and the Origin of the Nebular Variables},} \mnras, 168, 603,
  \dodoi{10.1093/mnras/168.3.603}

\bibitem[{P. {Madau} \& M. {Dickinson}(2014){Madau} \& {Dickinson}}]{madau14}
{Madau}, P., \& {Dickinson}, M. 2014, \bibinfo{title}{{Cosmic Star-Formation
  History},} \araa, 52, 415, \dodoi{10.1146/annurev-astro-081811-125615}

\bibitem[{C.~F. {Manara} {et~al.}(2018){Manara}, {Morbidelli}, \&
  {Guillot}}]{manara18}
{Manara}, C.~F., {Morbidelli}, A., \& {Guillot}, T. 2018, \bibinfo{title}{{Why
  do protoplanetary disks appear not massive enough to form the known exoplanet
  population?},} \aap, 618, L3, \dodoi{10.1051/0004-6361/201834076}

\bibitem[{D. {Maoz} {et~al.}(2014){Maoz}, {Mannucci}, \& {Nelemans}}]{maoz14}
{Maoz}, D., {Mannucci}, F., \& {Nelemans}, G. 2014,
  \bibinfo{title}{{Observational Clues to the Progenitors of Type Ia
  Supernovae},} \araa, 52, 107, \dodoi{10.1146/annurev-astro-082812-141031}

\bibitem[{F. {Matteucci}(2021){Matteucci}}]{matteucci21}
{Matteucci}, F. 2021, \bibinfo{title}{{Modelling the chemical evolution of the
  Milky Way},} \aapr, 29, 5, \dodoi{10.1007/s00159-021-00133-8}

\bibitem[{G. {Musiolik} \& G. {Wurm}(2019){Musiolik} \& {Wurm}}]{musiolik19}
{Musiolik}, G., \& {Wurm}, G. 2019, \bibinfo{title}{{Contacts of Water Ice in
  Protoplanetary Disks---Laboratory Experiments},} \apj, 873, 58,
  \dodoi{10.3847/1538-4357/ab0428}

\bibitem[{J.~R. {Najita} \& S.~J. {Kenyon}(2014){Najita} \&
  {Kenyon}}]{najita14}
{Najita}, J.~R., \& {Kenyon}, S.~J. 2014, \bibinfo{title}{{The mass budget of
  planet-forming discs: isolating the epoch of planetesimal formation},}
  \mnras, 445, 3315, \dodoi{10.1093/mnras/stu1994}

\bibitem[{J. {Nielsen} {et~al.}(2023){Nielsen}, {Gent}, {Bergemann}, {Eitner},
  \& {Johansen}}]{nielsen23}
{Nielsen}, J., {Gent}, M.~R., {Bergemann}, M., {Eitner}, P., \& {Johansen}, A.
  2023, \bibinfo{title}{{Planet formation throughout the Milky Way: Planet
  populations in the context of Galactic chemical evolution},} \aap, 678, A74,
  \dodoi{10.1051/0004-6361/202346697}

\bibitem[{K.~I. {{\"O}berg} \& E.~A. {Bergin}(2021){{\"O}berg} \&
  {Bergin}}]{oberg21}
{{\"O}berg}, K.~I., \& {Bergin}, E.~A. 2021, \bibinfo{title}{{Astrochemistry
  and compositions of planetary systems},} \physrep, 893, 1,
  \dodoi{10.1016/j.physrep.2020.09.004}

\bibitem[{K.~I. {{\"O}berg} {et~al.}(2011){{\"O}berg}, {Murray-Clay}, \&
  {Bergin}}]{oberg11}
{{\"O}berg}, K.~I., {Murray-Clay}, R., \& {Bergin}, E.~A. 2011,
  \bibinfo{title}{{The Effects of Snowlines on C/O in Planetary Atmospheres},}
  \apjl, 743, L16, \dodoi{10.1088/2041-8205/743/1/L16}

\bibitem[{E.~A. {Petigura} {et~al.}(2018){Petigura}, {Marcy}, {Winn}, {Weiss},
  {Fulton}, {Howard}, {Sinukoff}, {Isaacson}, {Morton}, \&
  {Johnson}}]{Petigura2018}
{Petigura}, E.~A., {Marcy}, G.~W., {Winn}, J.~N., {et~al.} 2018,
  \bibinfo{title}{{The California-Kepler Survey. IV. Metal-rich Stars Host a
  Greater Diversity of Planets},} \aj, 155, 89,
  \dodoi{10.3847/1538-3881/aaa54c}

\bibitem[{J.~B. {Pollack} {et~al.}(1996){Pollack}, {Hubickyj}, {Bodenheimer},
  {Lissauer}, {Podolak}, \& {Greenzweig}}]{pollack96}
{Pollack}, J.~B., {Hubickyj}, O., {Bodenheimer}, P., {et~al.} 1996,
  \bibinfo{title}{{Formation of the Giant Planets by Concurrent Accretion of
  Solids and Gas},} \icarus, 124, 62, \dodoi{10.1006/icar.1996.0190}

\bibitem[{R. {Rodr{\'\i}guez Mart{\'\i}nez} {et~al.}(2026){Rodr{\'\i}guez
  Mart{\'\i}nez}, {Pass}, {Cargile}, {DiTomasso}, {Charbonneau}, {Eastman}, \&
  {Latham}}]{rodriguezmartinez26}
{Rodr{\'\i}guez Mart{\'\i}nez}, R., {Pass}, E.~K., {Cargile}, P.~A., {et~al.}
  2026, \bibinfo{title}{{A Uniform Determination of the Bulk Metallicities and
  $\alpha$ Enrichments of Confirmed Exoplanet Systems with TRES},} \apj, 1004,
  91, \dodoi{10.3847/1538-4357/ae6ce2}

\bibitem[{K. {Ros} \& A. {Johansen}(2013){Ros} \& {Johansen}}]{ros13}
{Ros}, K., \& {Johansen}, A. 2013, \bibinfo{title}{{Ice condensation as a
  planet formation mechanism},} \aap, 552, A137,
  \dodoi{10.1051/0004-6361/201220536}

\bibitem[{Z. {Rustamkulov} {et~al.}(2023){Rustamkulov}, {Sing}, {Mukherjee},
  {May}, {Kirk}, {Schlawin}, {Line}, {Piaulet}, {Carter}, {Batalha}, {Goyal},
  {L{\'o}pez-Morales}, {Lothringer}, {MacDonald}, {Moran}, {Stevenson},
  {Wakeford}, {Espinoza}, {Bean}, {Batalha}, {Benneke}, {Berta-Thompson},
  {Crossfield}, {Gao}, {Kreidberg}, {Powell}, {Cubillos}, {Gibson}, {Leconte},
  {Molaverdikhani}, {Nikolov}, {Parmentier}, {Roy}, {Taylor}, {Turner},
  {Wheatley}, {Aggarwal}, {Ahrer}, {Alam}, {Alderson}, {Allen}, {Banerjee},
  {Barat}, {Barrado}, {Barstow}, {Bell}, {Blecic}, {Brande}, {Casewell},
  {Changeat}, {Chubb}, {Crouzet}, {Daylan}, {Decin}, {D{\'e}sert},
  {Mikal-Evans}, {Feinstein}, {Flagg}, {Fortney}, {Harrington}, {Heng}, {Hong},
  {Hu}, {Iro}, {Kataria}, {Kempton}, {Krick}, {Lendl}, {Lillo-Box}, {Louca},
  {Lustig-Yaeger}, {Mancini}, {Mansfield}, {Mayne}, {Miguel}, {Morello},
  {Ohno}, {Palle}, {Petit dit de la Roche}, {Rackham}, {Radica},
  {Ramos-Rosado}, {Redfield}, {Rogers}, {Shkolnik}, {Southworth}, {Teske},
  {Tremblin}, {Tucker}, {Venot}, {Waalkes}, {Welbanks}, {Zhang}, \&
  {Zieba}}]{rustamkulov23}
{Rustamkulov}, Z., {Sing}, D.~K., {Mukherjee}, S., {et~al.} 2023,
  \bibinfo{title}{{Early Release Science of the exoplanet WASP-39b with JWST
  NIRSpec PRISM},} \nat, 614, 659, \dodoi{10.1038/s41586-022-05677-y}

\bibitem[{N.~C. {Santos} {et~al.}(2004){Santos}, {Israelian}, \&
  {Mayor}}]{santos04}
{Santos}, N.~C., {Israelian}, G., \& {Mayor}, M. 2004,
  \bibinfo{title}{{Spectroscopic [Fe/H] for 98 extra-solar planet-host stars.
  Exploring the probability of planet formation},} \aap, 415, 1153,
  \dodoi{10.1051/0004-6361:20034469}

\bibitem[{N.~C. {Santos} {et~al.}(2017){Santos}, {Adibekyan}, {Dorn},
  {Mordasini}, {Noack}, {Barros}, {Delgado-Mena}, {Demangeon}, {Faria},
  {Israelian}, \& {Sousa}}]{santos17}
{Santos}, N.~C., {Adibekyan}, V., {Dorn}, C., {et~al.} 2017,
  \bibinfo{title}{{Constraining planet structure and composition from stellar
  chemistry: trends in different stellar populations},} \aap, 608, A94,
  \dodoi{10.1051/0004-6361/201731359}

\bibitem[{A.~B. {Savel} {et~al.}(2026){Savel}, {Kempton}, {May}, {Nixon}, {Ih},
  {Bennett}, \& {Wardenier}}]{savel26}
{Savel}, A.~B., {Kempton}, E. M.-R., {May}, E.~M., {et~al.} 2026,
  \bibinfo{title}{{Precise Determination of the Metallicity and C/O of WASP-39
  b From a Single JWST Instrument Mode with Phase-Resolved Cross-Correlation
  Retrievals},} arXiv e-prints, arXiv:2607.18409,
  \dodoi{10.48550/arXiv.2607.18409}

\bibitem[{D. {Schoonenberg} \& C.~W. {Ormel}(2017){Schoonenberg} \&
  {Ormel}}]{schoonenberg17}
{Schoonenberg}, D., \& {Ormel}, C.~W. 2017, \bibinfo{title}{{Planetesimal
  formation near the snowline: in or out?},} \aap, 602, A21,
  \dodoi{10.1051/0004-6361/201630013}

\bibitem[{J.~D. {Simon} {et~al.}(2026){Simon}, {Rodriguez}, {Yana Galarza},
  {Latham}, {DiTomasso}, {Collins}, {Schulte}, {Chiti}, {Quinn}, {Mardini},
  {Kanodia}, {Teske}, {Ferguson}, {Yee}, {Tan}, {Alsubai}, {Barkaoui},
  {Benkhaldoun}, {Bernacki}, {Bhattacharya}, {de Leon}, {Deveny}, {Everett},
  {Fukuda}, {Fukui}, {Gillon}, {Gupta}, {Howell}, {Jehin}, {Lacedelli}, {Lark},
  {Littlefield}, {Murgas}, {Narita}, {Palle}, {Parviainen}, {Popowicz},
  {Schwarz}, {Shporer}, {Soubkiou}, \& {Wilkin}}]{simon26}
{Simon}, J.~D., {Rodriguez}, J.~E., {Yana Galarza}, J., {et~al.} 2026,
  \bibinfo{title}{{TOI-7169 b: A Hot Jupiter Transiting a Metal-poor Star},}
  \aj, 172, 118, \dodoi{10.3847/1538-3881/ae7f02}

\bibitem[{O.~N. {Snaith} {et~al.}(2014){Snaith}, {Haywood}, {Di Matteo},
  {Lehnert}, {Combes}, {Katz}, \& {G{\'o}mez}}]{snaith14}
{Snaith}, O.~N., {Haywood}, M., {Di Matteo}, P., {et~al.} 2014,
  \bibinfo{title}{{The Dominant Epoch of Star Formation in the Milky Way Formed
  the Thick Disk},} \apjl, 781, L31, \dodoi{10.1088/2041-8205/781/2/L31}

\bibitem[{D.~J. {Stevenson} \& J.~I. {Lunine}(1988){Stevenson} \&
  {Lunine}}]{stevenson88}
{Stevenson}, D.~J., \& {Lunine}, J.~I. 1988, \bibinfo{title}{{Rapid formation
  of Jupiter by diffusive redistribution of water vapor in the solar nebula},}
  \icarus, 75, 146, \dodoi{10.1016/0019-1035(88)90133-9}

\bibitem[{A. {Telleschi} {et~al.}(2007){Telleschi}, {G{\"u}del}, {Briggs},
  {Audard}, \& {Palla}}]{telleschi07}
{Telleschi}, A., {G{\"u}del}, M., {Briggs}, K.~R., {Audard}, M., \& {Palla}, F.
  2007, \bibinfo{title}{{X-ray emission from T Tauri stars and the role of
  accretion: inferences from the XMM-Newton extended survey of the Taurus
  molecular cloud},} \aap, 468, 425, \dodoi{10.1051/0004-6361:20066565}

\bibitem[{B.~M. {Tinsley}(1979){Tinsley}}]{tinsley79}
{Tinsley}, B.~M. 1979, \bibinfo{title}{{Stellar lifetimes and abundance ratios
  in chemical evolution},} \apj, 229, 1046, \dodoi{10.1086/157039}

\bibitem[{J.~J. {Tobin} {et~al.}(2023){Tobin}, {van 't Hoff}, {Leemker}, {van
  Dishoeck}, {Paneque-Carre{\~n}o}, {Furuya}, {Harsono}, {Persson}, {Cleeves},
  {Sheehan}, \& {Cieza}}]{tobin23}
{Tobin}, J.~J., {van 't Hoff}, M. L.~R., {Leemker}, M., {et~al.} 2023,
  \bibinfo{title}{{Deuterium-enriched water ties planet-forming disks to comets
  and protostars},} \nat, 615, 227, \dodoi{10.1038/s41586-022-05676-z}

\bibitem[{K. {Wada} {et~al.}(2013){Wada}, {Tanaka}, {Okuzumi}, {Kobayashi},
  {Suyama}, {Kimura}, \& {Yamamoto}}]{wada13}
{Wada}, K., {Tanaka}, H., {Okuzumi}, S., {et~al.} 2013, \bibinfo{title}{{Growth
  efficiency of dust aggregates through collisions with high mass ratios},}
  \aap, 559, A62, \dodoi{10.1051/0004-6361/201322259}

\bibitem[{D.~H. {Weinberg} {et~al.}(2019){Weinberg}, {Holtzman}, {Hasselquist},
  {Bird}, {Johnson}, {Shetrone}, {Sobeck}, {Allende Prieto}, {Bizyaev},
  {Carrera}, {Cohen}, {Cunha}, {Ebelke}, {Fernandez-Trincado},
  {Garc{\'\i}a-Hern{\'a}ndez}, {Hayes}, {J{\"o}nsson}, {Lane}, {Majewski},
  {Malanushenko}, {M{\'e}sz{\'a}ros}, {Nidever}, {Nitschelm}, {Pan}, {Rix},
  {Rybizki}, {Schiavon}, {Schneider}, {Wilson}, \& {Zamora}}]{weinberg19}
{Weinberg}, D.~H., {Holtzman}, J.~A., {Hasselquist}, S., {et~al.} 2019,
  \bibinfo{title}{{Chemical Cartography with APOGEE: Multi-element Abundance
  Ratios},} \apj, 874, 102, \dodoi{10.3847/1538-4357/ab07c7}

\bibitem[{M. {Xiang} \& H.-W. {Rix}(2022){Xiang} \& {Rix}}]{xiang22}
{Xiang}, M., \& {Rix}, H.-W. 2022, \bibinfo{title}{{A time-resolved picture of
  our Milky Way's early formation history},} \nat, 603, 599,
  \dodoi{10.1038/s41586-022-04496-5}

\bibitem[{K. {Zhang} {et~al.}(2021){Zhang}, {Booth}, {Law}, {Bosman},
  {Schwarz}, {Bergin}, {{\"O}berg}, {Andrews}, {Guzm{\'a}n}, {Walsh}, {Qi},
  {van 't Hoff}, {Long}, {Wilner}, {Huang}, {Czekala}, {Ilee}, {Cataldi},
  {Bergner}, {Aikawa}, {Teague}, {Bae}, {Loomis}, {Calahan}, {Alarc{\'o}n},
  {M{\'e}nard}, {Le Gal}, {Sierra}, {Yamato}, {Nomura}, {Tsukagoshi},
  {P{\'e}rez}, {Trapman}, {Liu}, \& {Furuya}}]{zhang21}
{Zhang}, K., {Booth}, A.~S., {Law}, C.~J., {et~al.} 2021,
  \bibinfo{title}{{Molecules with ALMA at Planet-forming Scales (MAPS). V. CO
  Gas Distributions},} \apjs, 257, 5, \dodoi{10.3847/1538-4365/ac1580}

\bibitem[{J.~K. {Zink} {et~al.}(2023){Zink}, {Hardegree-Ullman},
  {Christiansen}, {Petigura}, {Boley}, {Bhure}, {Rice}, {Yee}, {Isaacson},
  {Fernandes}, {Howard}, {Blunt}, {Lubin}, {Chontos}, {Pidhorodetska}, \&
  {MacDougall}}]{zink23}
{Zink}, J.~K., {Hardegree-Ullman}, K.~K., {Christiansen}, J.~L., {et~al.} 2023,
  \bibinfo{title}{{Scaling K2. VI. Reduced Small-planet Occurrence in
  High-galactic-amplitude Stars},} \aj, 165, 262,
  \dodoi{10.3847/1538-3881/acd24c}

\end{thebibliography}
\bibliographystyle{aasjournalv7}

\end{document}